\documentclass[pdflatex,sn-mathphys-num]{sn-jnl}
\usepackage{graphicx}%
\usepackage{multirow}%
\usepackage{amsmath,amssymb,amsfonts}%
\usepackage{amsthm}%
\usepackage{mathrsfs}%
\usepackage[title]{appendix}%
\usepackage{xcolor}%
\usepackage{textcomp}%
\usepackage{manyfoot}%
\usepackage{booktabs}%
\usepackage{algorithm}%
\usepackage{algorithmicx}%
\usepackage{algpseudocode}%
\usepackage{listings}%
\usepackage{siunitx}%
\usepackage{xr-hyper}    
\usepackage{hyperref}%
\usepackage{lmodern}%
\usepackage{upgreek}
\unnumbered
\begin{document}

\title[Article Title]{Common decoherence sweet-spots in hole spin qubits with aligned quantization axes}

\author[1]{\fnm{Federico} \sur{Poggiali}}
\author[1]{\fnm{Marion} \sur{Bassi}}
\author[2]{\fnm{Cornelius} \sur{Carlsson}}
\author[1]{\fnm{Dario} \sur{Denora}}
\author[1]{\fnm{Lucas E. A.} \sur{Stehouwer}}
\author[1]{\fnm{Davide} \sur{Costa}}
\author[1]{\fnm{Davide} \sur{Degli Esposti}}
\author[1]{\fnm{Menno} \sur{Veldhorst}}
\author[1]{\fnm{Asser} \sur{Elsayed}}
\author*[1]{\fnm{Giordano} \sur{Scappucci}}\email{g.scappucci@tudelft.nl}

\affil[1]{\orgdiv{QuTech and Kavli Institute of Nanoscience}, \orgname{Delft University of Technology}, 
\orgaddress{\street{Lorentzweg 1}, \postcode{2628 CJ} \city{Delft}, \country{The Netherlands}}}
\affil[2]{\orgdiv{Department of Engineering Science}, \orgname{University of Oxford}, 
\orgaddress{\postcode{OX1 3PJ} \city{Oxford}, \country{United Kingdom}}}

\maketitle

\section{Abstract}
The strong spin-orbit interaction of holes enables fast and local qubit control, but also couples spin qubits to charge noise.
Decoherence sweet spots can suppress dephasing by rendering qubits first-order insensitive to charge noise at specific magnetic field orientations.
Extending this protection to qubit arrays, however, requires aligned quantization axes and a uniform response to electric fields, which can be disrupted by lattice distortions and electrostatic non-uniformity.
Here we study the anisotropic coherence enhancement of two hole spin qubits in low-disorder Ge/SiGe heterostructures grown on a Ge wafer.
The qubits, 200 nm apart and embedded in a quantum dot crossbar array, have matching $g$-tensors and retain well-aligned quantization axes for any considered magnetic-field orientation.
By mapping the longitudinal spin-electric susceptibility, we identify common decoherence sweet spots and demonstrate that coherence enhancement requires the concurrent suppression of charge and hyperfine noise.
Under these conditions and in the low-field regime, we measure an extended Hahn-echo coherence time of $396(5)\, \upmu\mathrm{s}$ corresponding to a quality factor of 364.
These demonstrations provide a basis for extending noise-protected operation from a minimal two-site array to larger spin-qubit devices.

\section{Main}\label{sec1}

Hole spin qubits in strained Ge/SiGe heterostructures have rapidly emerged as a promising platform for spin-based quantum computation~\cite{scappucci_germanium_2020}. The sizeable spin-orbit interaction enables fast all-electrical manipulation~\cite{hendrickx_fast_2020},
while the light effective mass~\cite{lodari_light_2019} relaxes fabrication requirements for gate-defined quantum dots~\cite{hendrickx_single-hole_2020}. The same spin-orbit interaction, however, couples the spin degree of freedom to fluctuations in the local electrostatic environment, opening a path to decoherence~\cite{hendrickx_single-hole_2020, terrazos_theory_2021, wang_modeling_2024, wang_dephasing_2025}. This coupling and the resulting noise sensitivity are highly anisotropic for hole spin qubits in strained Ge~\cite{hendrickx_sweet-spot_2024} because the predominantly heavy-hole symmetry of the valence-band ground state (pseudospin $J_{\textrm{z}}=\pm\frac{3}{2}$) induces a highly anisotropic $g$-tensor~\cite{winkler_spin_2008}. At specific magnetic-field orientations, this anisotropy can minimize the impact of charge noise, defining operational decoherence sweet spots at which coherence times of hole spin qubits are strongly enhanced. Such sweet-spots have been demonstrated in Si~\cite{piot_single_2022, bassi_optimal_2026} and Ge~\cite{hendrickx_sweet-spot_2024}. 

Nevertheless, extending this protection from individual qubits to larger arrays is challenging. Theoretical studies predict that variations in electrostatic confinement and strain from local lattice deformations can induce qubit to qubit variations in the $g$-tensor~\cite{mauro_geometry_2024, valvo_electrically_2025}. 
Furthermore, strain-induced dislocations may further contribute to qubit variability through their electronic and magnetic activity~\cite{regazzoni_electronic_2026}.
As a consequence, each qubit may require a distinct optimal operating point, achieved via magnetic field orientation or local electrical tuning~\cite{liles_electrical_2021, crippa_electrical_2018}. Obtaining common sweet spots therefore relies on sufficiently uniform spin response and electrostatic landscape across neighbouring sites. 
Variations in $g$-factors~\cite{wang_operating_2024,hendrickx_sweet-spot_2024,seidler_spatial_2025,kelly_2026,dijkema_simultaneous_2026,orekhov_2026,massai_2026} have so far been reported in Ge/SiGe heterostructures grown on Si substrates, where sizeable strain fluctuations have been observed~\cite{corley-wiciak_nanoscale_2023}. 
One possible avenue to increase $g$-tensor uniformity is to reduce structural disorder arising from the heteroepitaxial accommodation of lattice mismatch in the strained Ge/SiGe semiconductor qubit host. Replacing the conventional Si substrate with Ge, reduces the lattice mismatch between the strained quantum well and the substrate by a factor of four, resulting in nearly an order-of-magnitude lower threading-dislocation density and longer-wavelength cross-hatch features, accompanied by a reduced bandwidth of strain fluctuations in the quantum well~\cite{stehouwer_germanium_2023}. Qubits in these heterostructures show consistently low charge noise across different locations on the wafer~\cite{stehouwer_exploiting_2025} with robust and localised control in a 10-spin qubit array~\cite{john_robust_2025}. 

Here we study the occurrence of common decoherence sweet spots in neighbouring hole spin qubits embedded in a crossbar architecture and fabricated in this low-disorder heterostructure. The two qubits exhibit closely matching $g$-tensors and aligned spin quantization axes, resulting in overlapping conditions for strongly suppressing the Ising-like interaction between heavy-hole spins and the $^{73}$Ge nuclear spin bath\cite{hendrickx_sweet-spot_2024, bosco_fully_2021, fischer_spin_2008}. We then comprehensively map the longitudinal spin-electric susceptibility (LSES)~\cite{venitucci_electrical_2018} as a function of applied magnetic-field orientation and identify common decoherence sweet spots for both qubits without imposing stringent requirements on the electrical tuning of their confinement potentials. We study spin dephasing at one of these sweet spots as a function of magnetic-field magnitude and demonstrate extended Hahn-echo coherence.

\section{Germanium two-qubit tile in a crossbar}\label{sec2}

\begin{figure}[ht]
    \centering
    \includegraphics[width=\linewidth]{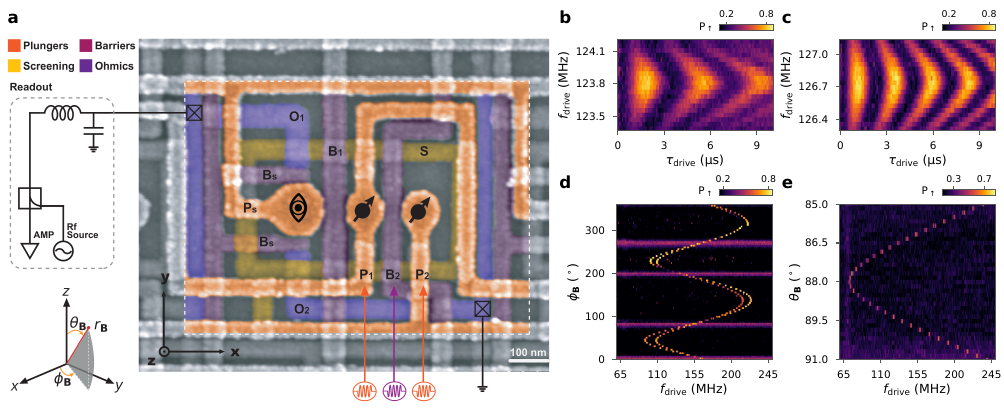}
    \caption{\textbf{A hole spin qubit pair with matching Larmor frequencies.}
        \textbf{a}, False-coloured scanning electron microscope image of a tile within a crossbar device nominally identical to the one measured. The tile comprises a sensing dot and a double quantum dot with plunger gates ($P_\mathrm{S}$, $P_1$, $P_2$), barrier gates ($B_\mathrm{S}$, $B_1$, $B_2$), ohmic contacts ($O_1$, $O_2$), and a screening gate ($S$). $P_1$, $P_2$, and $B_2$ are lines configured for EDSR driving and fast pulsing for operating qubit 1 ($Q_1$), qubit 2 ($Q_2$) and tuning their interaction. The bottom left diagram illustrates the spherical coordinate reference frame for the magnetic field ($\mathbf{B}$) in the laboratory frame ($x, y, z$). The orientation is defined by the azimuthal angle $\phi_{\mathbf{B}}$ in the $x$-$y$ plane and the polar angle $\theta_{\mathbf{B}}$ measured from the $z$ axis. \textbf{b,c}, Rabi chevron patterns for qubits $Q_1$ and $Q_2$, respectively, showing the up state probability ($P_{\uparrow}$) as a function of drive time ($\tau_{\mathrm{drive}}$) and drive frequency ($f_{\mathrm{drive}}$), for the spherical coordinates $\phi_{\mathbf{B}}$ = 24°, $\theta_{\mathbf{B}}$ = 90°. \textbf{d,e}, Larmor frequency maps for $Q_1$ and $Q_2$ at a constant magnetic field magnitude $\lvert\mathbf{B}\rvert=30\,\mathrm{mT}$, showing $P_{\uparrow}$ as a function of $f_{\mathrm{drive}}$ and varying \textbf{B} orientation. In \textbf{d} $\phi_{\mathbf{B}}$ is swept at fixed $\theta_{\mathbf{B}} = 90^\circ$; in \textbf{e} $\theta_{\mathbf{B}}$ is swept at fixed $\phi_{\mathbf{B}} = 90^\circ$.}
    \label{fig:1}
\end{figure}

Our experiment is performed on a single tile within a larger crossbar chip known as QARPET and described in~\cite{tosato_crossbar_2026}. Here the device is fabricated on a strained Ge/SiGe heterostructure grown on a Ge(001) substrate~\cite{stehouwer_germanium_2023}. The tile, shown in Fig.~\ref{fig:1}a, comprises a double quantum dot coupled to a nearby single-hole transistor that serves as a charge sensor and provides unique tile addressability in the QARPET architecture~\cite{tosato_crossbar_2026}. The single-hole transistor is connected via ohmic contact ($O_1$) to an off-chip LC tank circuit for RF reflectometry readout of the double-dot charge state. For our coordinate system, we define the laboratory frame $x$-axis as corresponding to the in-plane [110] crystallographic direction, aligned to the tile inter-dot axis. The $z$ axis is taken parallel to the heterostructure [001] growth direction and corresponds to the out-of-plane direction. The orientation of the magnetic field ($\mathbf{B}$), depicted in the bottom left of Fig.~\ref{fig:1}a, is defined by the azimuthal angle $\phi_{\mathbf{B}}$ in the $x$-$y$ plane and the polar angle $\theta_{\mathbf{B}}$ measured from the $z$ axis.

The double dot is tuned and operated in the (1,1) charge configuration for defining two spin qubits, with $Q_1$ localised beneath plunger gate $P_1$ and $Q_2$ localised beneath plunger gate $P_2$. The centre-to-centre separation of these plungers is nominally 200~nm, which is much smaller than the few-micrometer length scale characterising strain and topographic fluctuations in this heterostructure~\cite{stehouwer_germanium_2023}. Between the dot plungers, a barrier gate ($B_2$) controls the inter-dot tunnel coupling. All three gates ($P_1$, $P_2$, $B_2$) are additionally wired to high-frequency lines for driving and fast pulsing. A second barrier gate ($B_1$) sets the tunnel coupling between the sensor and the first dot. Spin initialization and readout rely on Pauli spin blockade (see Supplementary Section~1). Coherent manipulation of the individual spins is driven by electric dipole spin resonance (EDSR)~\cite{bulaev_electric_2007, hendrickx_single-hole_2020} and the corresponding Rabi chevron patterns for the two qubits are shown in Fig.~\ref{fig:1}b,c.

To fit the qubit $g$-tensors we measured the Larmor frequencies ($f_L$) of $Q_1$ and $Q_2$ as a function of the external magnetic field orientation at a constant magnetic field magnitude $\lvert\mathbf{B}\rvert$ of 30 mT, varying $\phi_{\mathbf{B}}$ at $\theta_{\mathbf{B}} = 90^\circ$ and $\theta_{\mathbf{B}}$ at $\phi_{\mathbf{B}} = 30^\circ$, $45^\circ$, and $90^\circ$ (Supplementary Sections~2 and 3). The two representative maps in Fig.~\ref{fig:1}d,e reveal strikingly similar Larmor frequencies that closely track each other across field orientations, indicating similar $g$-tensors for the two qubits. This contrasts analogous maps reported for heterostructures grown on a Si substrate (see for example Fig.~1b in~\cite{seidler_spatial_2025}).

\section{Matching \ensuremath{g}-tensors and quantization axes}\label{sec3}

\begin{figure}[ht]
    \centering
    \includegraphics[width=\linewidth]{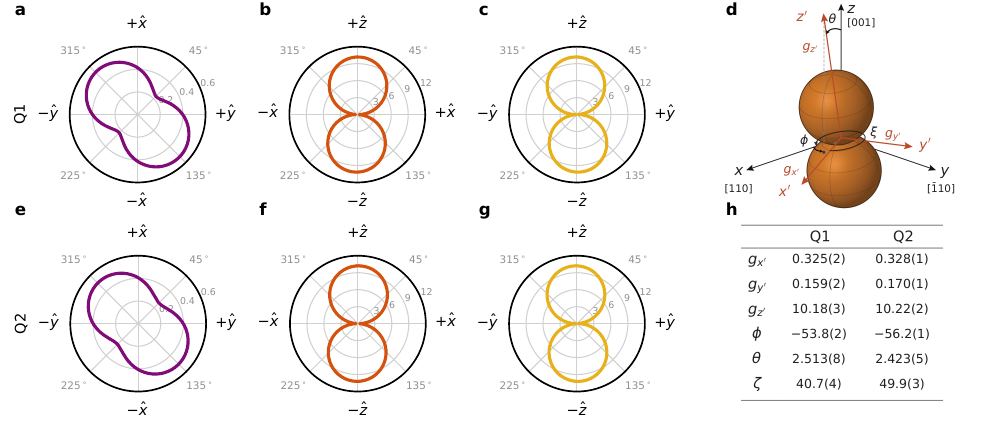}
    \caption{\textbf{Aligned $g$-tensors.} \textbf{a--c, e--g}, Cross section of the fitted $g$-tensor of  $Q_1$ (\textbf{a--c}) and $Q_2$ (\textbf{e--g}) in the $x$-$y$ plane (\textbf{a,e}), $x$-$z$ plane (\textbf{b,f}), and $y$-$z$ plane (\textbf{c,g}) of the laboratory frame. The corresponding measurements of the $g$-tensor, obtained by tracking the Larmor frequency, are shown in Supplementary Fig.~2 and further discussed in Supplementary Section~2.  \textbf{d}, Schematics of the (zyz) Euler rotation angles $\phi, \theta$, and $\zeta$ of the principal $g$-tensor axes defining the quantum-dot frame (red, $x'$,$y'$,$z'$) in relation to the laboratory frame (black, $x$,$y$,$z$). The crystal directions are indicated in brackets. \textbf{h}, Overview for $Q_1$ and $Q_2$ of the Euler angles $\phi, \theta$, and $\zeta$ and principal components ${g}_{x^{\prime}}$, ${g}_{y^{\prime}}$, and ${g}_{z^{\prime}}$.}
    \label{fig:2}
\end{figure}

The effective $g$-factor ($g^*$) at each magnetic field orientation is extracted from the measured Zeeman splitting, via $g^* = h f_L / (\mu_B B)$, where $h$ is the Planck constant and $\mu_B$ the Bohr magneton.
Following the notation in~\cite{hendrickx_sweet-spot_2024}, the $g$-tensor for both qubits $Q_1$ and $Q_2$ is then reconstructed in the laboratory frame as the rotated diagonal matrix $\mathbf{g}_{\text{LAB}} = \mathbf{R}\,\operatorname{diag}(g_{x'}, g_{y'}, g_{z'})\,\mathbf{R}^{-1}$, where the rotation $\mathbf{R}$ is defined by the Euler angles $\phi$, $\theta$, and $\zeta$ corresponding to successive intrinsic rotations around axes $zyz$ (see Methods), and $g_{x'}$, $g_{y'}$, $g_{z'}$ define $g^*$ along the $g$-tensor principal axes ${x'}$, ${y'}$, ${z'}$ (Fig.~\ref{fig:2}d).
The fitted $g$-tensors are shown in Fig.~\ref{fig:2}a--c ($Q_1$) and e--g ($Q_2$), for cross-sections in the $x-y$, $x-z$, and $y-z$ planes, respectively, while the principal components and Euler angles are reported in Fig.~\ref{fig:2}h.
Consistent with the tracked Larmor frequencies (Fig.~\ref{fig:1}d,e), the two qubits exhibit $g$-tensor cross-sections that are all closely matched in shape and orientation (see Supplementary Section~2).
Quantitatively, the dominant out-of-plane principal component $g_{z^{\prime}}$ differs by only $0.3\%$ and the in-plane component $g_{x^{\prime}}$ by $1.0\%$, both within the fit uncertainty, while the smallest component $g_{y^{\prime}}$ differs by $7\%$, an absolute difference of only 0.011.
Accordingly, the in-plane $g$-tensor anisotropy ratio $g_{x^{\prime}} / g_{y^{\prime}}$ changes by only $\sim 6 \%$ (from 2.05 for $Q_1$ to 1.93 for $Q_2$), indicating a consistent spin response to in-plane magnetic fields.
Importantly, this similarity between qubits extends to the orientation of their $g$-tensor principal-axis.
The polar tilt $\theta$ from the growth axis is small and nearly equal for both qubits.
The resulting difference of the effective in plane rotation angle $(\phi + \zeta)$ is $6.8^\circ$, indicating closely aligned principal-axis frames. Together, these results establish a high degree of uniformity in both the magnitude and orientation of the two qubits $g$-tensors.

\begin{figure}[ht]
    \centering
    \includegraphics[width=\linewidth]{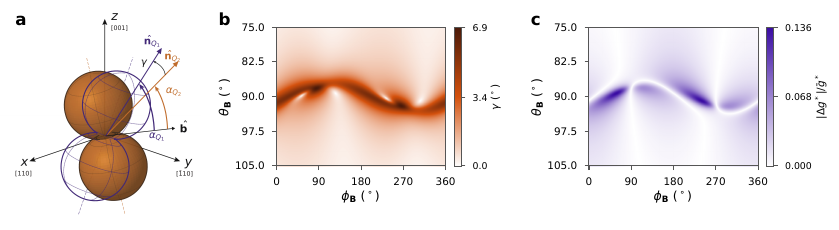}
    \caption{\textbf{Maps of angle between quantization axes and effective $g$-factor difference.} \textbf{a},  Schematic diagram of the relevant angles in the laboratory frame. The quantization axes $\hat{\mathbf{n}}_{Q_i}$ set the qubit precession axes; $\alpha_{Q_i}$ is the angle between $\mathbf{\hat{b}}$ and $\hat{\mathbf{n}}_{Q_i}$, and $\gamma$ is the angle between $\hat{\mathbf{n}}_{Q_1}$ and $\hat{\mathbf{n}}_{Q_2}$. \textbf{b}, Map of the angle $\gamma$ as a function of the azimuth angle $\phi_{\mathbf{B}}$ and polar angle $\theta_{\mathbf{B}}$ defining the external magnetic field orientation. Across the full swept range $\gamma$ remains below $6.9^\circ$, achieved at $(\theta_{\mathbf{B}},\phi_{\mathbf{B}})=(91.9^\circ,265.5^\circ)$ confirming that the two qubits share a nearly common quantization axis for all accessible field directions. \textbf{c}, Map of the difference between effective $g$-factors of $Q_1$ and $Q_2$ ($\Delta g^*$) normalised by their average $\bar{g^*}$ as a function of $\phi_{\mathbf{B}}$ and $\theta_{\mathbf{B}}$.}
    \label{fig:3}
\end{figure}

This uniformity is directly reflected in both the qubit frequencies and the orientation of the quantization axes. Owing to the anisotropy of the $g$-tensor, the qubit precession axis is in general not parallel to the applied magnetic field (Fig.~\ref{fig:3}a).
We define $\gamma$ as the angle between the quantization axes $\hat{\mathbf{n}}_{Q_1}$ and $\hat{\mathbf{n}}_{Q_2}$ of the two qubits~\cite{hendrickx_sweet-spot_2024, john_robust_2025}.
Evaluating the fitted $g$-tensors over all magnetic-field orientations, we find that $\gamma$ remains below $\gamma_\mathrm{max} = 6.9(6)^\circ$, with the maximum reached for an in-plane field close to the $y'$ principal axis, the in-plane direction with the smallest $g$-tensor principal component (Fig.~\ref{fig:3}b).
The two qubits therefore share an almost common quantization axis over the full range of field orientations. 
Furthermore, this uniformity, obtained for a qubit pair in a Ge/SiGe heterostructure grown on a Ge wafer, preserves Pauli spin blockade for all in-plane field orientations. This is sharp contrast contrasts with all previously reported qubit pairs in heterostructures grown on Si wafers for which $\gamma_\mathrm{max}$ ranges from 
$30^\circ$ to $130^\circ$, with a median of $85^\circ$ over 13 pairs~\cite{hendrickx_sweet-spot_2024, seidler_spatial_2025, massai_2026, orekhov_2026, kelly_2026} (see Supplementary Section 3 and Supplementary Table~1).
On the other hand, a small degree of variability is necessary since qubit control requires the two spins to remain individually addressable.
This separation of the two Larmor frequencies is set by the same $g$-tensor difference.
Figure~\ref{fig:3}c maps the normalised effective $g$-factor difference $|\Delta g^*| / \bar{g^*}$ showing that the residual, orientation-tunable difference supplies the frequency separation needed, so that uniform quantization axes and distinguishable frequencies are realized simultaneously in the qubit pair.

\section{Longitudinal spin-electric susceptibility}\label{sec4}

\begin{figure}[ht]
    \centering
    \includegraphics[width=\linewidth]{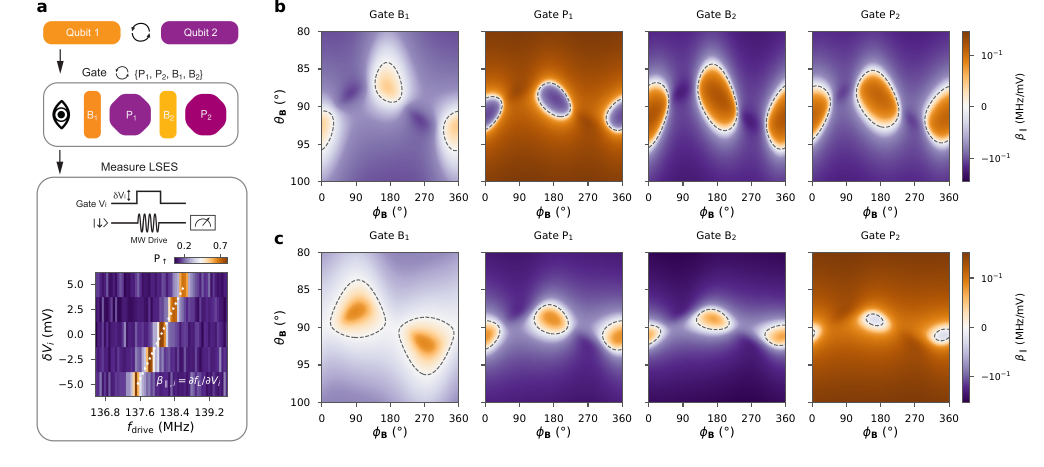}
    \caption{\textbf{Measurements of longitudinal spin-electric susceptibility.} \textbf{a}, 
    The lower panel shows the measured up-state probability $P_{\mathrm{\uparrow}}$ as a function of $f_{\mathrm{drive}}$ to probe the qubit resonance Larmor frequency $f_L$ while varying a voltage pulse amplitude $\delta V_i$ applied to a specific gate (see schematic in top panel). These measurements are obtained by sweeping $P_2$ for qubit $Q_1$ resonance, with field orientation $(\theta_{\mathbf{B}},\phi_{\mathbf{B}}) = (90^\circ,15^\circ)$. The slope of this frequency response allows for the extraction of the longitudinal spin-electric susceptibility (LSES) $\beta_{\|,i}=\frac{\partial f_L}{\partial V_i}$. This measurement is repeated for the eight qubit-gate combinations and at different field orientations. 
    \textbf{b,c}, LSES $\beta_{\|}$ for $Q_1$ and $Q_2$, respectively, specific to gates $B_1$, $P_1$, $B_2$, and $P_2$ (left to right) and extracted from measurements similar to the one in panel \textbf{a}. $\beta_{\|}$ is mapped as a function of azimuthal angle $\phi_{\mathbf{B}}$ and polar angle $\theta_{\mathbf{B}}$, characterising the orientation of the magnetic field. The LSES vanishes along the grey dashed lines ($\beta_{\|} = 0$).}
\label{fig:4}
\end{figure}

The schematics in Fig.~\ref{fig:4}a illustrate the measurement of the longitudinal spin-electric susceptibility (LSES), defined as $\beta_{\|} = \partial f_L / \partial V$, which quantifies the first-order sensitivity of the qubit Larmor frequency to fluctuations in gate voltage.
By monitoring the Larmor frequency while sequentially applying square voltage pulses to each of the four gates defining the double quantum dot potential ($P_1$, $P_2$, $B_1$ and $B_2$), we quantify the effective contribution of each gate to the modulation of the qubit's $g$-tensor (see Methods and Supplementary Section 4).
Dephasing sweet spots for charge noise are expected at magnetic-field orientations where $\beta_{\|} = 0$, suppressing first-order sensitivity to voltage fluctuations on the corresponding gate~\cite{piot_single_2022, bassi_optimal_2026}.

Figures \ref{fig:4}b,c show these modulations around the sample plane for qubits $Q_1$ and $Q_2$, respectively. The angular maps reveal sweet spots with a ring-like morphology, outlined by grey dashed lines, that are diametrically opposed and situated around the equator of the $g$-tensor for each spin.
These rings enclose regions of high charge sensitivity, or hotspots, where the qubit resonance is highly sensitive to electric-field fluctuations.
This observed topology is remarkably consistent with theoretical simulations of spin-orbit qubits in the presence of dominant homogeneous strain~\cite{mauro_geometry_2024}. Compared with the sweet spots reported for holes in Si~\cite{bassi_optimal_2026, shamim_electrical_2026}, those observed here are notably narrow, remaining tightly concentrated around the in-plane ($\theta_{\mathbf{B}}=90^\circ$), within a $\pm10^\circ$ range.

\section{Common decoherence sweet-spots}\label{sec5}

\begin{figure}[ht]
    \centering
    \includegraphics[width=\linewidth]{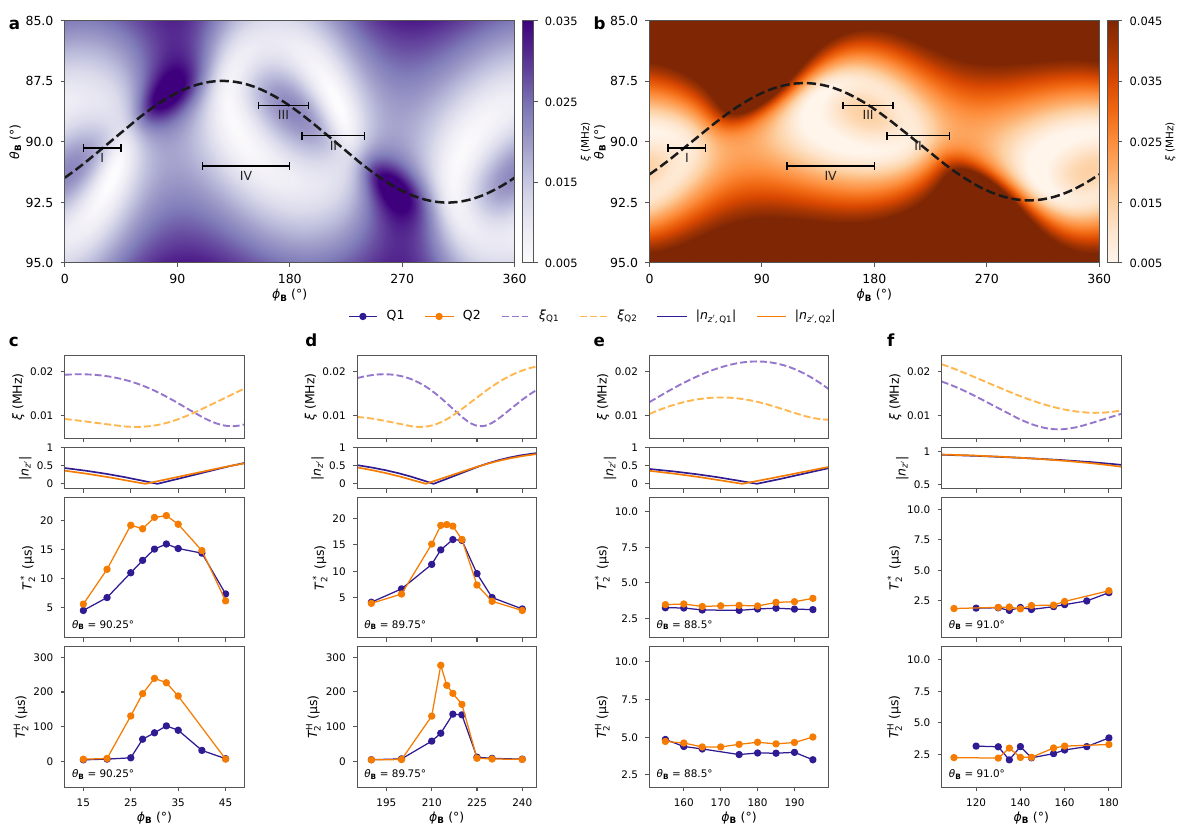}
    \caption{\textbf{Common decoherence sweet-spots.} (\textbf{a,b}) Effective longitudinal spin-electric susceptibility $\xi$  for $Q_1$ (\textbf{a}) and $Q_2$ (\textbf{b}) mapped as a function of azimuthal angle $\phi_{\mathbf{B}}$ and polar angle $\theta_{\mathbf{B}}$ at $\lvert\mathbf{B}\rvert$= 30mT. Lighter regions correspond to reduced spin-electric susceptibility $\xi \propto 1/T_2^*$ and protection against charge noise. The superimposed dashed grey lines denote, for each qubit, the plane spanned by the $g$-tensor principal components $\mathbf{g}_{x^{\prime}}$ and $\mathbf{g}_{y^{\prime}}$. For magnetic fields oriented on this plane, the principal component of the quantization axis $n_{z'} = \hat{\mathbf n}\cdot\hat{\mathbf z}'$ vanishes and suppression of hyperfine coupling is expected for heavy hole qubits. Four black line segments identify the regions of interest I, II, III, IV, where coherence times for $Q_1$ and $Q_2$ are measured at $\lvert\mathbf{B}\rvert$= 30mT. (\textbf{c--f}) Measured Ramsey ($T_2^*$) and Hahn echo ($T_2^{\mathrm{H}}$) coherence times of both qubits (violet, $Q_1$; orange, $Q_2$) as a function of $\phi_{\mathbf{B}}$ at a fixed $\theta_{\mathbf{B}}$ in the four regions of interest. Each data is extracted from the average of repeated traces over \SI{10}{min}.
    Above the coherence-time panels, each column shows the corresponding profile of $\xi$ (dashed) and $|n_{z'}|$ (solid) along the same cut; $|n_{z'}|$ vanishes where the magnetic field crosses the hyperfine protection plane. \textbf{c,d} Measurements within regions I ($\theta_{\mathbf{B}} = 90.25^{\circ}$) and II ($\theta_{\mathbf{B}} = 89.75^{\circ}$), where hyperfine protection plane and a charge noise sweet spot intersect. \textbf{e}, Measurements within region III ($\theta_{\mathbf{B}} = 88.5^{\circ}$), where hyperfine protection plane and a charge noise hotspot intersect. \textbf{f} Measurements within region IV ($\theta_{\mathbf{B}} = 91.0^{\circ}$), comprising a charge-noise sweet spot but not intersecting the hyperfine protection plane.}
    \label{fig:5}
    
\end{figure}

To identify optimal magnetic field orientations where both charge-noise and hyperfine-induced dephasing are reduced and coherence times enhanced, we consider the electrical noise susceptibility and hyperfine protection conditions together in Fig.~\ref{fig:5}a,b for the two qubits, respectively. We combine the individual gate responses $\beta_{\|,i}$ from measurements in Fig.~\ref{fig:4} into a figure of merit, $\xi$, that estimates the overall effective spin-electric susceptibility and it is proportional to the estimated charge-noise-induced dephasing rate:
\begin{equation}
\xi = \sqrt{\sum_{i \in \{P_1,P_2,B_1,B_2\}}\left(\Delta V_i^{\mathrm{rms}}\,\beta_{\|,i}\right)^2}.
\end{equation}
Here, $\Delta V_i^{\mathrm{rms}}$ represents, for each considered gate, the effective voltage fluctuations from an ensemble of two-level fluctuators whose electric noise shares the spatial symmetry of the corresponding gate~\cite{mauro_geometry_2024} (see Supplementary Section~5). The resulting $\xi$ maps in Fig.~\ref{fig:5}a,b are remarkably similar for $Q_1$ and $Q_2$, retaining the characteristic ring-like regions of reduced sensitivity to electrical fluctuations. For heavy holes in germanium, the predominantly Ising-like hyperfine interaction favours operation with magnetic fields lying in the plane spanned by the $g$-tensor principal axes $x'$ and $y'$~\cite{fischer_spin_2008,hendrickx_sweet-spot_2024}, known as hyperfine protection plane. The corresponding planes obtained from the measurements in Fig.~\ref{fig:2} are indicated by the dashed lines in Fig.~\ref{fig:5}a,b. Because the principal axes of the two qubits are closely aligned, these planes almost coincide and both qubits share a common condition to achieve hyperfine protection. Their overlap with the regions of reduced electrical susceptibility identifies magnetic-field orientations where both dephasing mechanisms can be simultaneously suppressed. 
We therefore select regions of interest where to perform coherence time measurements of $Q_1$ and $Q_2$. These regions are indicated by black segments in Fig.~\ref{fig:5}a,b and are defined by distinct ranges of $\phi_{\mathbf{B}}$ at a fixed $\theta_{\mathbf{B}}$: Regions I and II, where both protection mechanisms overlap; III, where hyperfine protection coincides with a hotspot for electric susceptibility; and IV, where electric susceptibility is reduced but hyperfine protection is absent.

Measurements of coherence times over these four regions are shown in Fig.~\ref{fig:5}c--f, respectively (Ramsey $T_2^*$, middle panels; Hahn-echo $T_2^{\mathrm{H}}$, bottom panels) and are performed at $\lvert\mathbf{B}\rvert$= 30mT. Additionally we report in the top panels the respective values for $\xi$ and the principal component of the quantization axis $n_{z'} = \hat{\mathbf n}\cdot\hat{\mathbf z}'$ (see Methods).
For this discussion we choose $Q2$ as our reference qubit and we measure how $Q1$ coherence follows: in regions I and II (Fig.~\ref{fig:5}c,d), both qubits exhibit pronounced coherence maxima near $(\theta_{\mathbf{B}},\phi_{\mathbf{B}})\approx (90.25^\circ,33^\circ)$ and $(89.75^\circ,215^\circ)$, respectively. 
These maxima nearly coincide with vanishing $n_{z'}$, marking the crossing of the hyperfine protection plane. In the first region, $Q_2$ reaches $T_2^* \approx \SI{21}{\micro\second}$, a fourfold enhancement relative to the beginning of the scan,  and $T_2^{\mathrm{H}} \approx \SI{240}{\micro\second}$; $Q_1$ shows a less pronounced enhancement, with $T_2^*\approx\SI{16}{\micro\second}$ and $T_2^{\mathrm{H}}\approx\SI{100}{\micro\second}$.
We attribute the lower coherence of $Q_1$ to the minimum of its spin-electric susceptibility $\xi$ (at $\theta_{\mathbf{B}} = 90.25^{\circ}$) being slightly offset from its hyperfine protection plane (top panel of Fig.~\ref{fig:5}c), such that the two protection mechanisms do not fully coincide.
Proximity of $Q_2$ to the charge sensor might further contribute to the lower enhancement~\cite{park_passive_2025}.
In region II we observe a similar  coherence enhancement, with $Q_2$ reaching $T_2^*\approx\SI{19}{\micro\second}$ and $T_2^{\mathrm{H}}\approx\SI{275}{\micro\second}$, while $Q_1$ reaches $T_2^*\approx\SI{16}{\micro\second}$ and $T_2^{\mathrm{H}}\approx\SI{135}{\micro\second}$. At the field orientations where a maximum is observed, Hahn echo extends coherence by up to a factor of $\approx 14$ for $Q_2$ and $\approx 8$ for $Q_1$, indicating that despite operating at the sweet spot there is a remaining low-frequency noise contribution that can be suppressed by refocusing. Importantly, the closely matching angular dependence of the coherence times demonstrates common sweet spots for $Q_1$ and $Q_2$ arising from the aligned quantization axes and enabled by their overlapping regions of low electric susceptibility.

In contrast, regions III and IV show no comparable coherence enhancement when only one noise mechanism is suppressed. In region III (Fig.~\ref{fig:5}e), the magnetic-field scan crosses the hyperfine protection plane, marked by a minimum in $|n_{z'}|$, but remains within a hotspot of high electric susceptibility: $T_2^*$ remains limited to $\approx\SI{3}{\micro\second}$, while $T_2^{\mathrm{H}}$ ranges from 3.5 to \SI{5}{\micro\second}, indicating that charge noise is the limiting mechanism. Similarly for region IV, which probes reduced electric sensitivity away from the hyperfine protection plane: $T_2^*$ stays limited to $\approx$ 2 to $\SI{3}{\micro\second}$, consistent with hyperfine-induced dephasing. Together, these measurements demonstrate that only a concurrent suppression of electric and hyperfine noise promotes enhancement of qubit coherence times.

\section{Enhanced spin coherence in the low field regime}\label{sec6}
\begin{figure}[ht]
    \centering
    \includegraphics[width=0.5\linewidth]{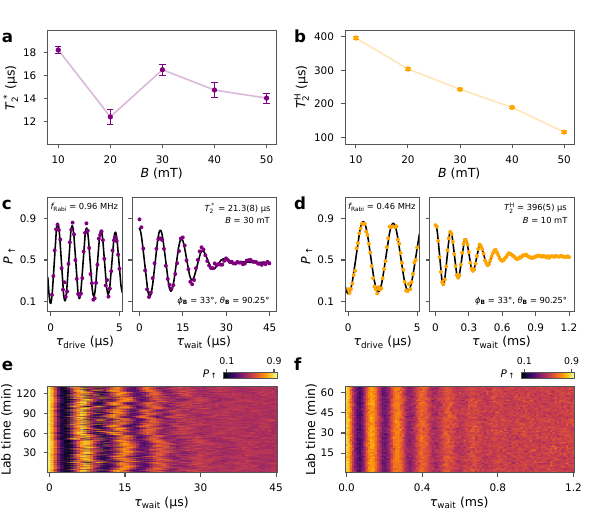}
    \caption{\textbf{Extended coherence times of $Q_2$ at optimal magnetic field orientation}. \textbf{a}, Ramsey free-induction decay ($T_2^*$) as a function of magnetic field magnitude at orientation $\theta_{\mathbf{B}} = 90.25^\circ$ and $\phi_{\mathbf{B}} = 33^\circ$. Each point is a 30-minute average, demonstrating a maximum $T_2^*$ of 18.2(3) $\upmu\mathrm{s}$ at 10 mT. \textbf{b}, Hahn-echo coherence time ($T_2^{\text{H}}$) as a function of magnetic field magnitude, averaged over 30-minute intervals, demonstrating a maximum $T_2^{\text{H}}$ of 396(5) $\upmu\mathrm{s}$. Error bars in \textbf{a} and \textbf{b} represent the uncertainty on the fit. \textbf{c}, Rabi oscillations (left) showing the spin-up state probability ($P_{\mathrm{\uparrow}}$) as a function of driving time ($\tau_{\mathrm{drive}}$) at a frequency $f_{\text{Rabi}} = 0.96$ MHz. The corresponding Ramsey decay (right) showing $P_{\mathrm{\uparrow}}$ as a function of free-evolution time ($\tau_{\mathrm{wait}}$), yielding $T_2^* = 21.1(6)$ $\upmu\mathrm{s}$ at $B = 30$ mT (extracted from a 5-minute averaging window of the 120-minute measurement in \textbf{e}). \textbf{d}, Rabi driving (left) showing $P_{\mathrm{\uparrow}}$ as a function of $\tau_{\mathrm{drive}}$ at $f_{\text{Rabi}} = 0.46$ MHz and the corresponding Hahn echo decay (right) showing $P_{\mathrm{\uparrow}}$ as a function of $\tau_{\mathrm{wait}}$ at $B = 10$ mT (extracted from a 30-minute averaging window of the 60-minute measurement in \textbf{f}), capturing the maximum $T_2^{\text{H}} = 396(5)$ $\upmu\mathrm{s}$ used to compute the qubit quality factor. \textbf{e,f}, Repeated measurement of Ramsey and Hahn echo decay, respectively, showing $P_{\mathrm{\uparrow}}$ as a function of $\tau_{\mathrm{wait}}$ and laboratory time. The repeated measurements are over a 120-minute and a 60-minute time window for Ramsey and Hahn-echo decays, respectively.} 
    \label{fig:6}
    
\end{figure}

Having aligned the magnetic field to the sweet spot condition identified in region I (Fig.~\ref{fig:5}c), we measure the coherence of $Q_2$, the best-performing qubit, as the magnetic field is reduced from $50$ to $10~\mathrm{mT}$. $T_2^{*}$ remains between 12 and 18~$\upmu\mathrm{s}$, with no clear field dependence (Fig.~\ref{fig:6}a). In contrast, $T_2^{\mathrm{H}}$ (Fig.~\ref{fig:6}b) increases monotonically to $396(5)~\upmu\mathrm{s}$ at $10~\mathrm{mT}$, a more than threefold enhancement. The weak field dependence of $T_2^{*}$ is consistent with quasi-static Overhauser-field fluctuations from the $^{73}$Ge nuclear bath~\cite{fischer_spin_2008, bosco_fully_2021}. Hahn echo suppresses this slow contribution, revealing a field-dependent decoherence mechanism. Since charge-noise-induced Larmor-frequency fluctuations scale with $|\mathbf{B}|$, a $1/f$ charge-noise spectrum is consistent with $T_2^{\mathrm{H}}$ increasing
approximately as $1/|\mathbf{B}|$~\cite{yoneda_quantum-dot_2018}, as previously observed in Si nanowires~\cite{piot_single_2022} and planar Ge hole qubits~\cite{hendrickx_sweet-spot_2024}.
Notably, this extended coherence does not come at the expense of driving speed, with Rabi frequencies remaining in the sub-MHz range~\cite{massai_engineering_2026, yu_optimising_2026}. At $B = 30~\mathrm{mT}$, we obtain a Ramsey quality factor $Q^{*} = 2 f_\mathrm{Rabi} T_2^{*} \approx 40$ (Fig.~\ref{fig:6}c) and a Hahn-echo quality factor $Q^{\mathrm{H}} = 2 f_\mathrm{Rabi} T_2^{\mathrm{H}} = 364$ (Fig.~\ref{fig:6}d). These values are extracted from the best-performing 5-minute and 30-minute windows, respectively, of the repeated measurements shown in Fig.~\ref{fig:6}e,f. They place $Q_2$ among the most coherent hole spin qubits reported in planar Ge~\cite{hendrickx_sweet-spot_2024, john_robust_2025, yu_optimising_2026}.
The repeated measurements underlying these quality factors also reveal the distinct sensitivity of Ramsey and Hahn-echo coherence to slow frequency fluctuations. Ramsey fringes (Fig.~\ref{fig:6}e) drift between repetitions on a timescale of several minutes, reducing the window-averaged $T_2^{*}$ relative to the best individual traces. In contrast, the Hahn-echo decay envelope (Fig.~\ref{fig:6}f) remains stable throughout the acquisition.

\section{Conclusions}\label{sec7}

In summary, we demonstrate that neighbouring hole spin qubits with sufficiently uniform $g$-tensors share optimal operating conditions. This uniformity is consistent with the reduced strain fluctuations and electrostatic disorder of Ge/SiGe heterostructures grown on Ge wafers~\cite{stehouwer_germanium_2023, stehouwer_exploiting_2025}, suggesting that variations in the local qubit environment remain small over their separation. Despite the strong $g$-tensor anisotropy, the angle between the two qubit quantization axes remains small across all accessible magnetic field orientations, while the residual differences in their $g$-factors provide the frequency separation required for individual addressability. The spin-electric susceptibilities of the two qubits are similarly matched, exhibiting ring-like charge-noise sweet spots consistent with theoretical predictions for a dominant homogeneous strain~\cite{mauro_geometry_2024}, further supporting the role of materials uniformity.

We show that both qubits reach their longest coherence times when the magnetic field lies near their common hyperfine-protection plane and within a region of reduced charge-noise sensitivity, without requiring individual electrostatic optimisation. Crucially, coherence enhancement is lost when operating in a charge-noise hotspot, indicating that electrical noise remains the limiting mechanism even under hyperfine-protected conditions.
Under enhancement conditions, we measure a Hahn echo coherence time approaching $400\, \upmu\mathrm{s}$ at 10 mT. This is in line with the value previously projected using a nuclear-spin free model of the same material platform~\cite{stehouwer_exploiting_2025}, a projection built on charge noise measured experimentally with dynamical decoupling on multiple qubits. The agreement indicates that magnetic-field alignment already unlocks much of the coherence expected from isotopic purification, while combining both approaches promises further gains since charge noise becomes the remaining limit.

These results highlight the need for more comprehensive models of decoherence sweet spots in Ge/SiGe hole spin qubits that treat charge-noise and hyperfine contributions on equal footing. More broadly, our findings suggest materials uniformity as a key ingredient for achieving mutual coherence enhancement conditions in hole spin qubit architectures.
Extending this study across the full QARPET crossbar~\cite{tosato_crossbar_2026} would establish how $g$-tensor uniformity varies with distance and, therefore, the limits over which common sweet spots may persist in larger arrays.

\section{Methods}\label{sec8}

\subsection*{Ge/SiGe heterostructure growth.} 

The Ge/SiGe heterostructure used in this work was grown following the procedure in~\cite{stehouwer_germanium_2023, stehouwer_exploiting_2025}. Epitaxial growth was carried out by reduced-pressure chemical vapour deposition in an ASMI Epsilon 2000 reactor on a 100 mm Ge(001) substrate. A \SI{2.5}{\micro\meter} strain-relaxed $\mathrm{Si}_{1-x}\mathrm{Ge}_{x}$ buffer was deposited at 800 °C, with the Si fraction $(1-x)$ stepped through 0.07, 0.13 and 0.17 to a final Ge fraction of $x = 0.83$. The final layers comprising a \SI{200}{\nano\meter} SiGe buffer, a \SI{16}{\nano\meter} Ge quantum well, a \SI{55}{\nano\meter} SiGe barrier and a sacrificial Si cap were deposited at 500 °C. The heterostructure used in this work supports a maximum hole mobility exceeding $2 \times 10^6 \mathrm{~cm}^2 \mathrm{~V}^{-1} \mathrm{~s}^{-1}$ measured at 1.7~K. 

\subsection*{Device fabrication.}
We measured a single tile of a crossbar device~\cite{tosato_crossbar_2026} comprising four gate layers, fabricated on top of the heterostructure using standard lift-off and overlapping gate techniques. The oxidized Si cap was removed in buffered oxide etch for 10 s, after which ohmic contacts were formed by e-gun evaporation of 30 nm Pt at a base pressure of $3 \times 10^{-6}$ mbar and a rate of 3 nm min$^{-1}$. The formation of platinum germanosilicide contacts was subsequently promoted by annealing in situ during the preconditioning stage preceding atomic layer deposition, before a 7-nm $\mathrm{Al_2O_3}$ gate dielectric was deposited at 300 $^\circ$C. Each gate layer was defined by electron-beam lithography. Metallization consisted of e-gun evaporation of 3 nm Ti followed by Pd, with lift-off in AR600-71 at 45 $^\circ$C under medium-high sonication for 1 h. The Pd thickness was 17 nm for the first layer and was increased by 10 nm for each subsequent layer to ensure film continuity over the underlying gates. Each gate layer was isolated from the next by a further 5 nm of $\mathrm{Al_2O_3}$, deposited by atomic layer deposition at 300 $^\circ$C prior to patterning of the following layer.

\subsection*{Measurement setup}
All measurements were performed in a Bluefors LD400 dilution refrigerator~\cite{bluefors_ld} at a mixing-chamber temperature of $\approx$100 mK. DC voltages were applied to the gates using battery-powered voltage sources, providing a low-noise reference for the operating point of the device. Baseband control and readout pulses were generated by a series of QCM and QRM modules that are part of a Qblox Cluster \cite{qblox_cluster}. The DC and pulsed signals were combined on-chip by means of bias tees, allowing fast gate manipulation to be superimposed on the static gate voltages.

The sample was mounted on a custom-made printed circuit board, which also carries the off-chip element of the resonator used for readout. Charge sensing was performed by radio-frequency reflectometry on a single-hole transistor coupled to a tank circuit. The signal reflected from the resonator was first amplified at the 4 K stage by a Cosmic Microwave Technologies CMT-BA1 cryogenic amplifier \cite{cmt_ba1}, providing $\approx$30 dB of gain. A further $\approx$40 dB of amplification was applied at room temperature, bringing the signal to the 1 V dynamic range of the digitizer module. To vary the orientation of the magnetic field, a 3-axis vector magnet (American Magnetics Inc.) \cite{ami_vector_magnet} is used up to 50 mT.

\subsection*{G matrix reconstruction}
The $g$-tensor of each qubit is obtained from the dependence of its Larmor
frequency on the direction of the applied magnetic field~\cite{venitucci_electrical_2018, crippa_electrical_2018}. Using a three-axis vector magnet, we set the field along a unit vector
$\hat{\mathbf{b}}=\left(\sin \theta_{\mathbf{B}} \cos \phi_{\mathbf{B}}, \sin \theta_{\mathbf{B}} \sin \phi_{\mathbf{B}}, \cos \theta_{\mathbf{B}}\right)$ and measure the qubit resonance $f_L$ by EDSR spectroscopy at a fixed magnitude $\mathrm{B} = 30\,\mathrm{mT}$. The effective $g$-factor for that direction is $g^* = h f_L/(\mu_B B)$. Each measurement constrains the projection of the tensor along the field,
\begin{equation}
    g^*(\hat{\mathbf{b}}) = |\mathbf{g}_{\text{LAB}}\hat{\mathbf{b}}|
    = \big(\hat{\mathbf{b}}^{\top}\mathbf{G}\,\hat{\mathbf{b}}\big)^{1/2},
    \qquad
    \mathbf{G} = \mathbf{g}_{\text{LAB}}^{\top}\mathbf{g}_{\text{LAB}},
\end{equation}
where $\mathbf{G}$ is the symmetric Zeeman tensor
\cite{venitucci_electrical_2018}. We parametrise
\begin{equation}
    \mathbf{g}_{\text{LAB}} = \mathbf{R}\,
    \operatorname{diag}(g_{x'}, g_{y'}, g_{z'})\,\mathbf{R}^{-1},
\end{equation}
with $\mathbf{R} = \mathbf{R}_z(\phi)\mathbf{R}_y(\theta)\mathbf{R}_z(\zeta)$ the $z$--$y$--$z$ rotation specified by Euler angles $(\phi, \theta, \zeta)$. This matrix describes the rotation from the laboratory frame to the quantum dot reference frame, so that $(g_{x'}, g_{y'}, g_{z'})$ are the principal
$g$-factors along the principal magnetic axes of the dot. The six parameters are determined by least-squares fitting $g^*(\hat{\mathbf{b}})$ to all measured orientations~\cite{liles_electrical_2021, hendrickx_sweet-spot_2024}. 

\subsection*{Quantization axis of the qubits}
The reconstructed Zeeman tensors also determine the quantization axis of each qubit. For our pair, we denote the two reconstructed tensors by $\mathbf{g}_{Q_1}$ and $\mathbf{g}_{Q_2}$, where $\mathbf{g}_{Q_i}$ is the tensor $\mathbf{g}_{\text{LAB}}$ of qubit $Q_i$ and $\mathbf{G}_{Q_i}=\mathbf{g}_{Q_i}^{\top}\mathbf{g}_{Q_i}$. The Zeeman Hamiltonian of $Q_i$ then reads
\begin{equation}
    H_{Q_i} = \frac{\mu_B}{2}\,\boldsymbol{\sigma}\cdot\big(\mathbf{g}_{Q_i}\mathbf{B}\big)
        = \frac{h}{2}\,\boldsymbol{\sigma}\cdot\mathbf{f}_{Q_i},
    \qquad
    \mathbf{f}_{Q_i} = \frac{\mu_B}{h}\,\mathbf{g}_{Q_i}\mathbf{B},
\end{equation}
where $\mathbf{f}_{Q_i}$ is the Larmor vector of the qubit. For each field orientation $\hat{\mathbf b}(\theta_{\mathbf B},\phi_{\mathbf B})$, its magnitude sets the Larmor frequency, $|\mathbf{f}_{Q_i}| = f_{L,Q_i}$, and its unit vector defines the quantization axis,
\begin{equation}
    \hat{\mathbf{n}}_{Q_i} = \frac{\mathbf{f}_{Q_i}}{|\mathbf{f}_{Q_i}|}
    = \frac{\mathbf{g}_{Q_i}\hat{\mathbf{b}}}{g^*_{Q_i}(\hat{\mathbf{b}})}.
\end{equation}

Because $\mathbf{g}_{Q_i}$ is anisotropic, $\hat{\mathbf{n}}_{Q_i}$ is in general not parallel to $\hat{\mathbf{b}}$. For any field orientation, the tensor rescales each component of the field along the principal axes by the corresponding principal $g$-factor. Since $g_{z'} \gg g_{x'}, g_{y'}$, the component of $\mathbf{B}$ along $z'$ is strongly amplified relative to the in-plane components, which pulls $\hat{\mathbf{n}}_{Q_i}$ towards $z'$. We quantify this effect by the angle $\alpha_{Q_i}$ between the field and the quantization axis, which describes how far the quantization axis is tilted away from the applied field direction:
\begin{equation}
    \cos\alpha_{Q_i} = \hat{\mathbf{b}}\cdot\hat{\mathbf{n}}_{Q_i}
    = \frac{\hat{\mathbf{b}}^{\top}\mathbf{g}_{Q_i}\,\hat{\mathbf{b}}}
           {\big(\hat{\mathbf{b}}^{\top}\mathbf{G}_{Q_i}\,\hat{\mathbf{b}}\big)^{1/2}}.
\end{equation}

Since $\mathbf{g}_{Q_1} \neq \mathbf{g}_{Q_2}$, the two qubits generally precess about different axes. We quantify the misalignment between the two quantization axes by the angle $\gamma$,
\begin{equation}
    \cos\gamma = \hat{\mathbf{n}}_{Q_1}\cdot\hat{\mathbf{n}}_{Q_2}
    = \frac{\hat{\mathbf{b}}^{\top}\mathbf{g}_{Q_1}^{\top}\mathbf{g}_{Q_2}\,\hat{\mathbf{b}}}
           {g^*_{Q_1}(\hat{\mathbf{b}})\,g^*_{Q_2}(\hat{\mathbf{b}})}.
\end{equation}

\subsection*{Out-of-plane component and hyperfine coupling}
In the heavy-hole approximation, the hyperfine coupling is predominantly Ising-like, $H_{\mathrm{hf}}\propto J_{z'}I_{z'}$\cite{fischer_spin_2008, eble_hole--nuclear_2009}, acting through the spin component along the principal axis $z'$. In our description of the Zeeman tensor, this axis is given by the unit vector
\begin{equation}
    \hat{\mathbf z}'=\mathbf R\hat{\mathbf z}=(\sin\theta\cos\phi,\sin\theta\sin\phi,\cos\theta)
\end{equation}
which corresponds to the growth direction tilted by the Euler angles $(\theta,\phi)$ and satisfies $\mathbf g_{Q_i}\hat{\mathbf z}' = g_{z'}\hat{\mathbf z}'$.
We quantify for each field orientation the principal component of the quantization axis as its projection onto $\hat{\mathbf z}'$,
\begin{equation}
    n_{z'}(\theta_{\mathbf B},\phi_{\mathbf B})
    = \hat{\mathbf n}\cdot\hat{\mathbf z}'
    = \frac{g_{z'}\,\big[\hat{\mathbf b}(\theta_{\mathbf B},\phi_{\mathbf B})\cdot\hat{\mathbf z}'\big]}{g^*(\theta_{\mathbf B},\phi_{\mathbf B})}.
\end{equation}

Fluctuations $\delta B_{\mathrm{hf}}$ of the effective Overhauser field act along
$\hat{\mathbf z}'$, such that the total field is
$\mathbf B = B\,\hat{\mathbf b} + \delta B_{\mathrm{hf}}\,\hat{\mathbf z}'$.
Expanding to first order in $\delta B_{\mathrm{hf}}$, we obtain
\begin{equation}
    f_L\simeq\frac{\mu_B}{h}g^*B+\lambda_{\mathrm{hf}}\,\delta B_{\mathrm{hf}},
    \qquad
    \lambda_{\mathrm{hf}}(\theta_{\mathbf B},\phi_{\mathbf B})
    =\frac{\mu_B}{h}\,g_{z'}\,n_{z'}(\theta_{\mathbf B},\phi_{\mathbf B})
\end{equation}
where $\lambda_{\mathrm{hf}}$ is the hyperfine analogue of the LSES
$\beta_{\|}$.
It vanishes for fields in the $x'$--$y'$ plane.
Because $g_{z'}\gg g_{x'},g_{y'}$, it rises steeply away from that plane, reaching 0.5 within about a degree (see Supplementary Section~5).
When hyperfine noise dominates, the quasi-static Overhauser field causes Gaussian fluctuations of the Larmor frequency with standard deviation $\sigma_{f,\mathrm{hf}}$\cite{merkulov_electron_2002, stehouwer_exploiting_2025}. In this limit 
\begin{equation}
    T^*_2 \simeq \frac{1}{\sqrt2\,\pi\,\sigma_{f,\mathrm{hf}}}
    \propto \frac{1}{g_{z'}\,|n_{z'}|}
\end{equation}.
The value of $g_{z'}$ sets the amplitude of the hyperfine coupling, while $n_{z'}$ sets its orientation dependence.

\subsection*{$\mathrm{d}G/\mathrm{d}V$ matrix reconstruction}
The electric response of each qubit is characterised by the derivative of its Zeeman tensor $\mathbf{G}$ with respect to the gate voltages~\cite{crippa_electrical_2018}. Differentiating
$h f_L = \mu_B B (\hat{\mathbf{b}}^{\top}\mathbf{G}\hat{\mathbf{b}})^{1/2}$ gives the longitudinal spin-electric susceptibility
\cite{michal_longitudinal_2021, mauro_geometry_2024}
\begin{equation}
    \beta_{\|,i}
    = \frac{\partial f_L}{\partial V_i}
    = \frac{\mu_B B}{2h}\,
      \frac{\hat{\mathbf{b}}^{\top}\mathbf{G}'_{i}\hat{\mathbf{b}}}
           {(\hat{\mathbf{b}}^{\top}\mathbf{G}\hat{\mathbf{b}})^{1/2}},
    \qquad
    \mathbf{G}'_{i} = \frac{\partial \mathbf{G}}{\partial V_i}.
    \label{eq:beta}
\end{equation}
For each gate $i \in \{P_1, P_2, B_1, B_2\}$ we apply a square pulse of amplitude $\delta V_i$ during the manipulation stage and record the shift of the qubit resonance, extracting $\beta_{\|,i}$ from a linear fit~\cite{piot_single_2022, bassi_optimal_2026}. Repeating this for different orientations of the magnetic field yields a susceptibility map per gate and per qubit. The orientation dependence of $\beta_{\|,i}$ therefore enters only through $\hat{\mathbf{b}}^{\top}\mathbf{G}'_{i}\hat{\mathbf{b}}$, so each map is described by the six independent components of the symmetric tensor $\mathbf{G}'_{i}$. We obtain them by least-squares fitting Eq.~\ref{eq:beta} to the measured maps, with $\mathbf{G}$ fixed to the value determined above
\cite{mauro_geometry_2024}.

\section{Data Availability}\label{sec9}

The raw data and analysis code and  supporting the findings of this study will be openly available in the Zenodo repository \href{www.doi.org/10.5281/zenodo.24743531}{10.5281/zenodo.24743531} at the time of publication.

\section{Acknowledgments}\label{sec10}

 We acknowledge D.H.A.J. ten Napel, B. Morana, and the team at the Else Kooi Laboratory of TU Delft for support with the ASMI Epsilon 2000 reactor that is used for the deposition of semiconductor heterostructures. We acknowledge S. de Snoo for support with software.
This work was supported by the Netherlands Organization for Scientific Research (NWO/OCW) via the Frontiers of Nanoscience program Open Competition Domain Science -- M program. The authors acknowledge support from the European Union through the IGNITE project (Grant Agreement No. 101069515) and the QLSI project (Grant Agreement No. 951852). This research was sponsored in part by the United States Army Research Office (Awards No. W911NF-23-1-0110 \& W911NF-24-2-0043), and by The Netherlands Ministry of Defence (Award No. QuBits R23/009). The views, conclusions, and recommendations contained in this document are those of the authors and are not necessarily endorsed nor should they be interpreted as representing the official policies, either expressed or implied, of the Army Research Office (ARO) or the U.S. Government, or The Netherlands Ministry of Defence. C.C. acknowledges support from the UKRI Doctoral Training Partnership related to EP/W524311/1 (project ref. 2887634).

\section{Author Contributions Statements}\label{sec11}
F.P. designed and fabricated the device on heterostructures provided by L.E.A.S., with contributions from D.C. and D.D.E. for material validation. F.P., M.B. and A.E. performed the qubit measurements and analysed the corresponding data. C.C. developed a method to improve the readout, and D.D. helped set up the experiment. M.B. and D.D were supervised by M. V. and F.P. was supervised by A.E., M.B. and G.S. F.P. and G.S. wrote the manuscript with input from all authors.

\section{Competing Interests Statement}\label{sec12}
G.S. and M.V. are founding advisors of Groove Quantum BV and declare equity interests.



\begin{thebibliography}{43}
\ifx \bisbn   \undefined \def \bisbn  #1{ISBN #1}\fi
\ifx \binits  \undefined \def \binits#1{#1}\fi
\ifx \bauthor  \undefined \def \bauthor#1{#1}\fi
\ifx \batitle  \undefined \def \batitle#1{#1}\fi
\ifx \bjtitle  \undefined \def \bjtitle#1{#1}\fi
\ifx \bvolume  \undefined \def \bvolume#1{\textbf{#1}}\fi
\ifx \byear  \undefined \def \byear#1{#1}\fi
\ifx \bissue  \undefined \def \bissue#1{#1}\fi
\ifx \bfpage  \undefined \def \bfpage#1{#1}\fi
\ifx \blpage  \undefined \def \blpage #1{#1}\fi
\ifx \burl  \undefined \def \burl#1{\textsf{#1}}\fi
\ifx \doiurl  \undefined \def \doiurl#1{\url{https://doi.org/#1}}\fi
\ifx \betal  \undefined \def \betal{\textit{et al.}}\fi
\ifx \binstitute  \undefined \def \binstitute#1{#1}\fi
\ifx \binstitutionaled  \undefined \def \binstitutionaled#1{#1}\fi
\ifx \bctitle  \undefined \def \bctitle#1{#1}\fi
\ifx \beditor  \undefined \def \beditor#1{#1}\fi
\ifx \bpublisher  \undefined \def \bpublisher#1{#1}\fi
\ifx \bbtitle  \undefined \def \bbtitle#1{#1}\fi
\ifx \bedition  \undefined \def \bedition#1{#1}\fi
\ifx \bseriesno  \undefined \def \bseriesno#1{#1}\fi
\ifx \blocation  \undefined \def \blocation#1{#1}\fi
\ifx \bsertitle  \undefined \def \bsertitle#1{#1}\fi
\ifx \bsnm \undefined \def \bsnm#1{#1}\fi
\ifx \bsuffix \undefined \def \bsuffix#1{#1}\fi
\ifx \bparticle \undefined \def \bparticle#1{#1}\fi
\ifx \barticle \undefined \def \barticle#1{#1}\fi
\bibcommenthead
\ifx \bconfdate \undefined \def \bconfdate #1{#1}\fi
\ifx \botherref \undefined \def \botherref #1{#1}\fi
\ifx \url \undefined \def \url#1{\textsf{#1}}\fi
\ifx \bchapter \undefined \def \bchapter#1{#1}\fi
\ifx \bbook \undefined \def \bbook#1{#1}\fi
\ifx \bcomment \undefined \def \bcomment#1{#1}\fi
\ifx \oauthor \undefined \def \oauthor#1{#1}\fi
\ifx \citeauthoryear \undefined \def \citeauthoryear#1{#1}\fi
\ifx \endbibitem  \undefined \def \endbibitem {}\fi
\ifx \bconflocation  \undefined \def \bconflocation#1{#1}\fi
\ifx \arxivurl  \undefined \def \arxivurl#1{\textsf{#1}}\fi
\csname PreBibitemsHook\endcsname

%%% 1
\bibitem[\protect\citeauthoryear{Scappucci et~al.}{2020}]{scappucci_germanium_2020}
\begin{barticle}
\bauthor{\bsnm{Scappucci}, \binits{G.}},
\bauthor{\bsnm{Kloeffel}, \binits{C.}},
\bauthor{\bsnm{Zwanenburg}, \binits{F.A.}},
\bauthor{\bsnm{Loss}, \binits{D.}},
\bauthor{\bsnm{Myronov}, \binits{M.}},
\bauthor{\bsnm{Zhang}, \binits{J.-J.}},
\bauthor{\bsnm{De~Franceschi}, \binits{S.}},
\bauthor{\bsnm{Katsaros}, \binits{G.}},
\bauthor{\bsnm{Veldhorst}, \binits{M.}}:
\batitle{The germanium quantum information route}.
\bjtitle{Nature Reviews Materials}
\bvolume{6}(\bissue{10}),
\bfpage{926}--\blpage{943}
(\byear{2020})
\doiurl{10.1038/s41578-020-00262-z}
\end{barticle}
\endbibitem

%%% 2
\bibitem[\protect\citeauthoryear{Hendrickx et~al.}{2020}]{hendrickx_fast_2020}
\begin{barticle}
\bauthor{\bsnm{Hendrickx}, \binits{N.W.}},
\bauthor{\bsnm{Franke}, \binits{D.P.}},
\bauthor{\bsnm{Sammak}, \binits{A.}},
\bauthor{\bsnm{Scappucci}, \binits{G.}},
\bauthor{\bsnm{Veldhorst}, \binits{M.}}:
\batitle{Fast two-qubit logic with holes in germanium}.
\bjtitle{Nature}
\bvolume{577}(\bissue{7791}),
\bfpage{487}--\blpage{491}
(\byear{2020})
\doiurl{10.1038/s41586-019-1919-3}
\end{barticle}
\endbibitem

%%% 3
\bibitem[\protect\citeauthoryear{Lodari et~al.}{2019}]{lodari_light_2019}
\begin{botherref}
\oauthor{\bsnm{Lodari}, \binits{M.}},
\oauthor{\bsnm{Tosato}, \binits{A.}},
\oauthor{\bsnm{Sabbagh}, \binits{D.}},
\oauthor{\bsnm{Schubert}, \binits{M.A.}},
\oauthor{\bsnm{Capellini}, \binits{G.}},
\oauthor{\bsnm{Sammak}, \binits{A.}},
\oauthor{\bsnm{Veldhorst}, \binits{M.}},
\oauthor{\bsnm{Scappucci}, \binits{G.}}:
Light effective hole mass in undoped {Ge}/{SiGe} quantum wells.
Physical Review B
\textbf{100}(4)
(2019)
\doiurl{10.1103/physrevb.100.041304}
\end{botherref}
\endbibitem

%%% 4
\bibitem[\protect\citeauthoryear{Hendrickx et~al.}{2020}]{hendrickx_single-hole_2020}
\begin{barticle}
\bauthor{\bsnm{Hendrickx}, \binits{N.W.}},
\bauthor{\bsnm{Lawrie}, \binits{W.I.L.}},
\bauthor{\bsnm{Petit}, \binits{L.}},
\bauthor{\bsnm{Sammak}, \binits{A.}},
\bauthor{\bsnm{Scappucci}, \binits{G.}},
\bauthor{\bsnm{Veldhorst}, \binits{M.}}:
\batitle{A single-hole spin qubit}.
\bjtitle{Nature Communications}
\bvolume{11}(\bissue{1}),
\bfpage{3478}
(\byear{2020})
\doiurl{10.1038/s41467-020-17211-7}
\end{barticle}
\endbibitem

%%% 5
\bibitem[\protect\citeauthoryear{Terrazos et~al.}{2021}]{terrazos_theory_2021}
\begin{barticle}
\bauthor{\bsnm{Terrazos}, \binits{L.A.}},
\bauthor{\bsnm{Marcellina}, \binits{E.}},
\bauthor{\bsnm{Wang}, \binits{Z.}},
\bauthor{\bsnm{Coppersmith}, \binits{S.N.}},
\bauthor{\bsnm{Friesen}, \binits{M.}},
\bauthor{\bsnm{Hamilton}, \binits{A.R.}},
\bauthor{\bsnm{Hu}, \binits{X.}},
\bauthor{\bsnm{Koiller}, \binits{B.}},
\bauthor{\bsnm{Saraiva}, \binits{A.L.}},
\bauthor{\bsnm{Culcer}, \binits{D.}},
\bauthor{\bsnm{Capaz}, \binits{R.B.}}:
\batitle{Theory of hole-spin qubits in strained germanium quantum dots}.
\bjtitle{Physical Review B}
\bvolume{103}(\bissue{12}),
\bfpage{125201}
(\byear{2021})
\doiurl{10.1103/PhysRevB.103.125201}
\end{barticle}
\endbibitem

%%% 6
\bibitem[\protect\citeauthoryear{Wang et~al.}{2024}]{wang_modeling_2024}
\begin{barticle}
\bauthor{\bsnm{Wang}, \binits{C.-A.}},
\bauthor{\bsnm{Ercan}, \binits{H.E.}},
\bauthor{\bsnm{Gyure}, \binits{M.F.}},
\bauthor{\bsnm{Scappucci}, \binits{G.}},
\bauthor{\bsnm{Veldhorst}, \binits{M.}},
\bauthor{\bsnm{Rimbach-Russ}, \binits{M.}}:
\batitle{Modeling of planar germanium hole qubits in electric and magnetic fields}.
\bjtitle{npj Quantum Information}
\bvolume{10}(\bissue{1}),
\bfpage{102}
(\byear{2024})
\doiurl{10.1038/s41534-024-00897-8}
\end{barticle}
\endbibitem

%%% 7
\bibitem[\protect\citeauthoryear{Wang et~al.}{2025}]{wang_dephasing_2025}
\begin{barticle}
\bauthor{\bsnm{Wang}, \binits{Z.}},
\bauthor{\bsnm{Gholizadeh}, \binits{S.}},
\bauthor{\bsnm{Hu}, \binits{X.}},
\bauthor{\bsnm{Das~Sarma}, \binits{S.}},
\bauthor{\bsnm{Culcer}, \binits{D.}}:
\batitle{Dephasing of planar {Ge} hole spin qubits due to \$1/f\$ charge noise}.
\bjtitle{Physical Review B}
\bvolume{111}(\bissue{15}),
\bfpage{155403}
(\byear{2025})
\doiurl{10.1103/PhysRevB.111.155403}
\end{barticle}
\endbibitem

%%% 8
\bibitem[\protect\citeauthoryear{Hendrickx et~al.}{2024}]{hendrickx_sweet-spot_2024}
\begin{barticle}
\bauthor{\bsnm{Hendrickx}, \binits{N.W.}},
\bauthor{\bsnm{Massai}, \binits{L.}},
\bauthor{\bsnm{Mergenthaler}, \binits{M.}},
\bauthor{\bsnm{Schupp}, \binits{F.J.}},
\bauthor{\bsnm{Paredes}, \binits{S.}},
\bauthor{\bsnm{Bedell}, \binits{S.W.}},
\bauthor{\bsnm{Salis}, \binits{G.}},
\bauthor{\bsnm{Fuhrer}, \binits{A.}}:
\batitle{Sweet-spot operation of a germanium hole spin qubit with highly anisotropic noise sensitivity}.
\bjtitle{Nature Materials}
\bvolume{23}(\bissue{7}),
\bfpage{920}--\blpage{927}
(\byear{2024})
\doiurl{10.1038/s41563-024-01857-5}
\end{barticle}
\endbibitem

%%% 9
\bibitem[\protect\citeauthoryear{Winkler et~al.}{2008}]{winkler_spin_2008}
\begin{barticle}
\bauthor{\bsnm{Winkler}, \binits{R.}},
\bauthor{\bsnm{Culcer}, \binits{D.}},
\bauthor{\bsnm{Papadakis}, \binits{S.J.}},
\bauthor{\bsnm{Habib}, \binits{B.}},
\bauthor{\bsnm{Shayegan}, \binits{M.}}:
\batitle{Spin orientation of holes in quantum wells}.
\bjtitle{Semiconductor Science and Technology}
\bvolume{23}(\bissue{11}),
\bfpage{114017}
(\byear{2008})
\doiurl{10.1088/0268-1242/23/11/114017}
\end{barticle}
\endbibitem

%%% 10
\bibitem[\protect\citeauthoryear{Piot et~al.}{2022}]{piot_single_2022}
\begin{barticle}
\bauthor{\bsnm{Piot}, \binits{N.}},
\bauthor{\bsnm{Brun}, \binits{B.}},
\bauthor{\bsnm{Schmitt}, \binits{V.}},
\bauthor{\bsnm{Zihlmann}, \binits{S.}},
\bauthor{\bsnm{Michal}, \binits{V.P.}},
\bauthor{\bsnm{Apra}, \binits{A.}},
\bauthor{\bsnm{Abadillo-Uriel}, \binits{J.C.}},
\bauthor{\bsnm{Jehl}, \binits{X.}},
\bauthor{\bsnm{Bertrand}, \binits{B.}},
\bauthor{\bsnm{Niebojewski}, \binits{H.}},
\bauthor{\bsnm{Hutin}, \binits{L.}},
\bauthor{\bsnm{Vinet}, \binits{M.}},
\bauthor{\bsnm{Urdampilleta}, \binits{M.}},
\bauthor{\bsnm{Meunier}, \binits{T.}},
\bauthor{\bsnm{Niquet}, \binits{Y.-M.}},
\bauthor{\bsnm{Maurand}, \binits{R.}},
\bauthor{\bsnm{Franceschi}, \binits{S.D.}}:
\batitle{A single hole spin with enhanced coherence in natural silicon}.
\bjtitle{Nature Nanotechnology}
\bvolume{17}(\bissue{10}),
\bfpage{1072}--\blpage{1077}
(\byear{2022})
\doiurl{10.1038/s41565-022-01196-z}
\end{barticle}
\endbibitem

%%% 11
\bibitem[\protect\citeauthoryear{Bassi et~al.}{2026}]{bassi_optimal_2026}
\begin{barticle}
\bauthor{\bsnm{Bassi}, \binits{M.}},
\bauthor{\bsnm{Rodríguez-Mena}, \binits{E.A.}},
\bauthor{\bsnm{Brun}, \binits{B.}},
\bauthor{\bsnm{Zihlmann}, \binits{S.}},
\bauthor{\bsnm{Nguyen}, \binits{T.}},
\bauthor{\bsnm{Champain}, \binits{V.}},
\bauthor{\bsnm{Abadillo-Uriel}, \binits{J.C.}},
\bauthor{\bsnm{Bertrand}, \binits{B.}},
\bauthor{\bsnm{Niebojewski}, \binits{H.}},
\bauthor{\bsnm{Maurand}, \binits{R.}},
\bauthor{\bsnm{Niquet}, \binits{Y.-M.}},
\bauthor{\bsnm{Jehl}, \binits{X.}},
\bauthor{\bsnm{De~Franceschi}, \binits{S.}},
\bauthor{\bsnm{Schmitt}, \binits{V.}}:
\batitle{Optimal operation of hole spin qubits}.
\bjtitle{Nature Physics}
\bvolume{22}(\bissue{1}),
\bfpage{75}--\blpage{80}
(\byear{2026})
\doiurl{10.1038/s41567-025-03106-1}
\end{barticle}
\endbibitem

%%% 12
\bibitem[\protect\citeauthoryear{Mauro et~al.}{2024}]{mauro_geometry_2024}
\begin{barticle}
\bauthor{\bsnm{Mauro}, \binits{L.}},
\bauthor{\bsnm{Rodríguez-Mena}, \binits{E.A.}},
\bauthor{\bsnm{Bassi}, \binits{M.}},
\bauthor{\bsnm{Schmitt}, \binits{V.}},
\bauthor{\bsnm{Niquet}, \binits{Y.-M.}}:
\batitle{Geometry of the dephasing sweet spots of spin-orbit qubits}.
\bjtitle{Physical Review B}
\bvolume{109}(\bissue{15}),
\bfpage{155406}
(\byear{2024})
\doiurl{10.1103/PhysRevB.109.155406}
\end{barticle}
\endbibitem

%%% 13
\bibitem[\protect\citeauthoryear{Valvo et~al.}{2025}]{valvo_electrically_2025}
\begin{botherref}
\oauthor{\bsnm{Valvo}, \binits{E.}},
\oauthor{\bsnm{Jakob}, \binits{M.}},
\oauthor{\bsnm{Vecchio}, \binits{P.D.}},
\oauthor{\bsnm{Rimbach-Russ}, \binits{M.}},
\oauthor{\bsnm{Bosco}, \binits{S.}}:
Electrically {Tuneable} {Variability} in {Germanium} {Hole} {Spin} {Qubits}.
arXiv.
arXiv:2512.12702 [cond-mat]
(2025).
\doiurl{10.48550/arXiv.2512.12702} .
\url{http://arxiv.org/abs/2512.12702}
\end{botherref}
\endbibitem

%%% 14
\bibitem[\protect\citeauthoryear{Regazzoni et~al.}{2026}]{regazzoni_electronic_2026}
\begin{barticle}
\bauthor{\bsnm{Regazzoni}, \binits{V.}},
\bauthor{\bsnm{Rovaris}, \binits{F.}},
\bauthor{\bsnm{Marzegalli}, \binits{A.}},
\bauthor{\bsnm{Montalenti}, \binits{F.}},
\bauthor{\bsnm{Scalise}, \binits{E.}}:
\batitle{Electronic states, spin-orbit coupling, and magnetism induced by $60^{\circ}$ dislocations in germanium}.
\bjtitle{Phys. Rev. B}
\bvolume{114},
\bfpage{245201}
(\byear{2026})
\doiurl{10.1103/n1dx-1k1b}
\end{barticle}
\endbibitem

%%% 15
\bibitem[\protect\citeauthoryear{Liles et~al.}{2021}]{liles_electrical_2021}
\begin{barticle}
\bauthor{\bsnm{Liles}, \binits{S.D.}},
\bauthor{\bsnm{Martins}, \binits{F.}},
\bauthor{\bsnm{Miserev}, \binits{D.S.}},
\bauthor{\bsnm{Kiselev}, \binits{A.A.}},
\bauthor{\bsnm{Thorvaldson}, \binits{I.D.}},
\bauthor{\bsnm{Rendell}, \binits{M.J.}},
\bauthor{\bsnm{Jin}, \binits{I.K.}},
\bauthor{\bsnm{Hudson}, \binits{F.E.}},
\bauthor{\bsnm{Veldhorst}, \binits{M.}},
\bauthor{\bsnm{Itoh}, \binits{K.M.}},
\bauthor{\bsnm{Sushkov}, \binits{O.P.}},
\bauthor{\bsnm{Ladd}, \binits{T.D.}},
\bauthor{\bsnm{Dzurak}, \binits{A.S.}},
\bauthor{\bsnm{Hamilton}, \binits{A.R.}}:
\batitle{Electrical control of the g tensor of the first hole in a silicon {MOS} quantum dot}.
\bjtitle{Physical Review B}
\bvolume{104}(\bissue{23}),
\bfpage{235303}
(\byear{2021})
\doiurl{10.1103/PhysRevB.104.235303}
\end{barticle}
\endbibitem

%%% 16
\bibitem[\protect\citeauthoryear{Crippa et~al.}{2018}]{crippa_electrical_2018}
\begin{barticle}
\bauthor{\bsnm{Crippa}, \binits{A.}},
\bauthor{\bsnm{Maurand}, \binits{R.}},
\bauthor{\bsnm{Bourdet}, \binits{L.}},
\bauthor{\bsnm{Kotekar-Patil}, \binits{D.}},
\bauthor{\bsnm{Amisse}, \binits{A.}},
\bauthor{\bsnm{Jehl}, \binits{X.}},
\bauthor{\bsnm{Sanquer}, \binits{M.}},
\bauthor{\bsnm{Laviéville}, \binits{R.}},
\bauthor{\bsnm{Bohuslavskyi}, \binits{H.}},
\bauthor{\bsnm{Hutin}, \binits{L.}},
\bauthor{\bsnm{Barraud}, \binits{S.}},
\bauthor{\bsnm{Vinet}, \binits{M.}},
\bauthor{\bsnm{Niquet}, \binits{Y.-M.}},
\bauthor{\bsnm{De~Franceschi}, \binits{S.}}:
\batitle{Electrical {Spin} {Driving} by \$g\$-{Matrix} {Modulation} in {Spin}-{Orbit} {Qubits}}.
\bjtitle{Physical Review Letters}
\bvolume{120}(\bissue{13}),
\bfpage{137702}
(\byear{2018})
\doiurl{10.1103/PhysRevLett.120.137702}
\end{barticle}
\endbibitem

%%% 17
\bibitem[\protect\citeauthoryear{Wang et~al.}{2024}]{wang_operating_2024}
\begin{barticle}
\bauthor{\bsnm{Wang}, \binits{C.-A.}},
\bauthor{\bsnm{John}, \binits{V.}},
\bauthor{\bsnm{Tidjani}, \binits{H.}},
\bauthor{\bsnm{Yu}, \binits{C.X.}},
\bauthor{\bsnm{Ivlev}, \binits{A.S.}},
\bauthor{\bsnm{Déprez}, \binits{C.}},
\bauthor{\bsnm{Van~Riggelen-Doelman}, \binits{F.}},
\bauthor{\bsnm{Woods}, \binits{B.D.}},
\bauthor{\bsnm{Hendrickx}, \binits{N.W.}},
\bauthor{\bsnm{Lawrie}, \binits{W.I.L.}},
\bauthor{\bsnm{Stehouwer}, \binits{L.E.A.}},
\bauthor{\bsnm{Oosterhout}, \binits{S.D.}},
\bauthor{\bsnm{Sammak}, \binits{A.}},
\bauthor{\bsnm{Friesen}, \binits{M.}},
\bauthor{\bsnm{Scappucci}, \binits{G.}},
\bauthor{\bsnm{De~Snoo}, \binits{S.L.}},
\bauthor{\bsnm{Rimbach-Russ}, \binits{M.}},
\bauthor{\bsnm{Borsoi}, \binits{F.}},
\bauthor{\bsnm{Veldhorst}, \binits{M.}}:
\batitle{Operating semiconductor quantum processors with hopping spins}.
\bjtitle{Science}
\bvolume{385}(\bissue{6707}),
\bfpage{447}--\blpage{452}
(\byear{2024})
\doiurl{10.1126/science.ado5915}
\end{barticle}
\endbibitem

%%% 18
\bibitem[\protect\citeauthoryear{Seidler et~al.}{2025}]{seidler_spatial_2025}
\begin{botherref}
\oauthor{\bsnm{Seidler}, \binits{I.}},
\oauthor{\bsnm{Hetényi}, \binits{B.}},
\oauthor{\bsnm{Sommer}, \binits{L.}},
\oauthor{\bsnm{Massai}, \binits{L.}},
\oauthor{\bsnm{Tsoukalas}, \binits{K.}},
\oauthor{\bsnm{Kelly}, \binits{E.G.}},
\oauthor{\bsnm{Orekhov}, \binits{A.}},
\oauthor{\bsnm{Aldeghi}, \binits{M.}},
\oauthor{\bsnm{Bedell}, \binits{S.W.}},
\oauthor{\bsnm{Paredes}, \binits{S.}},
\oauthor{\bsnm{Schupp}, \binits{F.J.}},
\oauthor{\bsnm{Mergenthaler}, \binits{M.}},
\oauthor{\bsnm{Salis}, \binits{G.}},
\oauthor{\bsnm{Fuhrer}, \binits{A.}},
\oauthor{\bsnm{Harvey-Collard}, \binits{P.}}:
Spatial uniformity of g-tensor and spin-orbit interaction in germanium hole spin qubits.
arXiv
(2025).
\doiurl{10.48550/arXiv.2510.03125} .
\url{http://arxiv.org/abs/2510.03125}
\end{botherref}
\endbibitem

%%% 19
\bibitem[\protect\citeauthoryear{Kelly et~al.}{2026}]{kelly_2026}
\begin{barticle}
\bauthor{\bsnm{Kelly}, \binits{E.G.}},
\bauthor{\bsnm{Massai}, \binits{L.}},
\bauthor{\bsnm{Het{\'e}nyi}, \binits{B.}},
\bauthor{\bsnm{Pita-Vidal}, \binits{M.}},
\bauthor{\bsnm{Orekhov}, \binits{A.}},
\bauthor{\bsnm{Carlsson}, \binits{C.}},
\bauthor{\bsnm{Seidler}, \binits{I.}},
\bauthor{\bsnm{Tsoukalas}, \binits{K.}},
\bauthor{\bsnm{Sommer}, \binits{L.}},
\bauthor{\bsnm{Aldeghi}, \binits{M.}},
\bauthor{\bsnm{Bedell}, \binits{S.W.}},
\bauthor{\bsnm{Paredes}, \binits{S.}},
\bauthor{\bsnm{Schupp}, \binits{F.J.}},
\bauthor{\bsnm{Mergenthaler}, \binits{M.}},
\bauthor{\bsnm{Fuhrer}, \binits{A.}},
\bauthor{\bsnm{Salis}, \binits{G.}},
\bauthor{\bsnm{Harvey-Collard}, \binits{P.}}:
\batitle{Identification and mitigation of errors in hole spin qubit readout}.
\bjtitle{Nature Electronics}
\bvolume{9},
\bfpage{1089}--\blpage{1097}
(\byear{2026})
\doiurl{10.1038/s41928-026-01705-1}
\end{barticle}
\endbibitem

%%% 20
\bibitem[\protect\citeauthoryear{Dijkema et~al.}{2026}]{dijkema_simultaneous_2026}
\begin{botherref}
\oauthor{\bsnm{Dijkema}, \binits{J.J.}},
\oauthor{\bsnm{Zhang}, \binits{X.}},
\oauthor{\bsnm{Bardakas}, \binits{A.}},
\oauthor{\bsnm{Bouman}, \binits{D.}},
\oauthor{\bsnm{Cuzzocrea}, \binits{A.}},
\oauthor{\bsnm{Driel}, \binits{D.}},
\oauthor{\bsnm{Girardi}, \binits{D.}},
\oauthor{\bsnm{Stehouwer}, \binits{L.E.A.}},
\oauthor{\bsnm{Scappucci}, \binits{G.}},
\oauthor{\bsnm{Zwerver}, \binits{A.M.J.}},
\oauthor{\bsnm{Hendrickx}, \binits{N.W.}}:
Simultaneous operation of an 18-qubit modular array in germanium.
arXiv.
Version Number: 1
(2026).
\doiurl{10.48550/ARXIV.2604.01063} .
\url{https://arxiv.org/abs/2604.01063}
\end{botherref}
\endbibitem

%%% 21
\bibitem[\protect\citeauthoryear{Orekhov et~al.}{2026}]{orekhov_2026}
\begin{botherref}
\oauthor{\bsnm{Orekhov}, \binits{A.}},
\oauthor{\bsnm{Jang}, \binits{W.}},
\oauthor{\bsnm{Zhang}, \binits{P.}},
\oauthor{\bsnm{Tsoukalas}, \binits{K.}},
\oauthor{\bsnm{Oppliger}, \binits{F.}},
\oauthor{\bsnm{De~Palma}, \binits{F.}},
\oauthor{\bsnm{Acinapura}, \binits{E.}},
\oauthor{\bsnm{Ryu}, \binits{Y.}},
\oauthor{\bsnm{Seidler}, \binits{I.}},
\oauthor{\bsnm{Sommer}, \binits{L.}},
\oauthor{\bsnm{Massai}, \binits{L.}},
\oauthor{\bsnm{Schupp}, \binits{F.J.}},
\oauthor{\bsnm{Mergenthaler}, \binits{M.}},
\oauthor{\bsnm{Bosco}, \binits{S.}},
\oauthor{\bsnm{Harvey-Collard}, \binits{P.}},
\oauthor{\bsnm{Scarlino}, \binits{P.}}:
Coherent and ultra-low-power {EDSR} with a flopping-mode spin qubit in germanium
(2026).
\url{https://arxiv.org/abs/2609.20775}
\end{botherref}
\endbibitem

%%% 22
\bibitem[\protect\citeauthoryear{Massai et~al.}{2026}]{massai_2026}
\begin{botherref}
\oauthor{\bsnm{Massai}, \binits{L.}},
\oauthor{\bsnm{Het{\'e}nyi}, \binits{B.}},
\oauthor{\bsnm{Kelly}, \binits{E.G.}},
\oauthor{\bsnm{Seidler}, \binits{I.}},
\oauthor{\bsnm{Tsoukalas}, \binits{K.}},
\oauthor{\bsnm{Aldeghi}, \binits{M.}},
\oauthor{\bsnm{Orekhov}, \binits{A.}},
\oauthor{\bsnm{Sommer}, \binits{L.}},
\oauthor{\bsnm{Pita-Vidal}, \binits{M.}},
\oauthor{\bsnm{L{\"u}pke}, \binits{U.}},
\oauthor{\bsnm{Paredes}, \binits{S.}},
\oauthor{\bsnm{Bedell}, \binits{S.W.}},
\oauthor{\bsnm{Schupp}, \binits{F.J.}},
\oauthor{\bsnm{Mergenthaler}, \binits{M.}},
\oauthor{\bsnm{Salis}, \binits{G.}},
\oauthor{\bsnm{Fuhrer}, \binits{A.}},
\oauthor{\bsnm{Harvey-Collard}, \binits{P.}}:
Engineering two-qubit gates via anisotropic exchange in germanium spin qubits
(2026).
\url{https://arxiv.org/abs/2608.16716}
\end{botherref}
\endbibitem

%%% 23
\bibitem[\protect\citeauthoryear{Corley-Wiciak et~al.}{2023}]{corley-wiciak_nanoscale_2023}
\begin{barticle}
\bauthor{\bsnm{Corley-Wiciak}, \binits{C.}},
\bauthor{\bsnm{Richter}, \binits{C.}},
\bauthor{\bsnm{Zoellner}, \binits{M.H.}},
\bauthor{\bsnm{Zaitsev}, \binits{I.}},
\bauthor{\bsnm{Manganelli}, \binits{C.L.}},
\bauthor{\bsnm{Zatterin}, \binits{E.}},
\bauthor{\bsnm{Schülli}, \binits{T.U.}},
\bauthor{\bsnm{Corley-Wiciak}, \binits{A.A.}},
\bauthor{\bsnm{Katzer}, \binits{J.}},
\bauthor{\bsnm{Reichmann}, \binits{F.}},
\bauthor{\bsnm{Klesse}, \binits{W.M.}},
\bauthor{\bsnm{Hendrickx}, \binits{N.W.}},
\bauthor{\bsnm{Sammak}, \binits{A.}},
\bauthor{\bsnm{Veldhorst}, \binits{M.}},
\bauthor{\bsnm{Scappucci}, \binits{G.}},
\bauthor{\bsnm{Virgilio}, \binits{M.}},
\bauthor{\bsnm{Capellini}, \binits{G.}}:
\batitle{Nanoscale {Mapping} of the {3D} {Strain} {Tensor} in a {Germanium} {Quantum} {Well} {Hosting} a {Functional} {Spin} {Qubit} {Device}}.
\bjtitle{ACS Applied Materials \& Interfaces}
\bvolume{15}(\bissue{2}),
\bfpage{3119}--\blpage{3130}
(\byear{2023})
\doiurl{10.1021/acsami.2c17395}
\end{barticle}
\endbibitem

%%% 24
\bibitem[\protect\citeauthoryear{Stehouwer et~al.}{2023}]{stehouwer_germanium_2023}
\begin{barticle}
\bauthor{\bsnm{Stehouwer}, \binits{L.E.A.}},
\bauthor{\bsnm{Tosato}, \binits{A.}},
\bauthor{\bsnm{Degli~Esposti}, \binits{D.}},
\bauthor{\bsnm{Costa}, \binits{D.}},
\bauthor{\bsnm{Veldhorst}, \binits{M.}},
\bauthor{\bsnm{Sammak}, \binits{A.}},
\bauthor{\bsnm{Scappucci}, \binits{G.}}:
\batitle{Germanium wafers for strained quantum wells with low disorder}.
\bjtitle{Applied Physics Letters}
\bvolume{123}(\bissue{9}),
\bfpage{092101}
(\byear{2023})
\doiurl{10.1063/5.0158262}
\end{barticle}
\endbibitem

%%% 25
\bibitem[\protect\citeauthoryear{Stehouwer et~al.}{2025}]{stehouwer_exploiting_2025}
\begin{barticle}
\bauthor{\bsnm{Stehouwer}, \binits{L.E.A.}},
\bauthor{\bsnm{Yu}, \binits{C.X.}},
\bauthor{\bsnm{Van~Straaten}, \binits{B.}},
\bauthor{\bsnm{Tosato}, \binits{A.}},
\bauthor{\bsnm{John}, \binits{V.}},
\bauthor{\bsnm{Degli~Esposti}, \binits{D.}},
\bauthor{\bsnm{Elsayed}, \binits{A.}},
\bauthor{\bsnm{Costa}, \binits{D.}},
\bauthor{\bsnm{Oosterhout}, \binits{S.D.}},
\bauthor{\bsnm{Hendrickx}, \binits{N.W.}},
\bauthor{\bsnm{Veldhorst}, \binits{M.}},
\bauthor{\bsnm{Borsoi}, \binits{F.}},
\bauthor{\bsnm{Scappucci}, \binits{G.}}:
\batitle{Exploiting strained epitaxial germanium for scaling low-noise spin qubits at the micrometre scale}.
\bjtitle{Nature Materials}
\bvolume{24}(\bissue{12}),
\bfpage{1906}--\blpage{1912}
(\byear{2025})
\doiurl{10.1038/s41563-025-02276-w}
\end{barticle}
\endbibitem

%%% 26
\bibitem[\protect\citeauthoryear{John et~al.}{2025}]{john_robust_2025}
\begin{barticle}
\bauthor{\bsnm{John}, \binits{V.}},
\bauthor{\bsnm{Yu}, \binits{C.X.}},
\bauthor{\bsnm{Van~Straaten}, \binits{B.}},
\bauthor{\bsnm{Rodríguez-Mena}, \binits{E.A.}},
\bauthor{\bsnm{Rodríguez}, \binits{M.}},
\bauthor{\bsnm{Oosterhout}, \binits{S.D.}},
\bauthor{\bsnm{Stehouwer}, \binits{L.E.A.}},
\bauthor{\bsnm{Scappucci}, \binits{G.}},
\bauthor{\bsnm{Rimbach-Russ}, \binits{M.}},
\bauthor{\bsnm{Bosco}, \binits{S.}},
\bauthor{\bsnm{Borsoi}, \binits{F.}},
\bauthor{\bsnm{Niquet}, \binits{Y.-M.}},
\bauthor{\bsnm{Veldhorst}, \binits{M.}}:
\batitle{Robust and localised control of a 10-spin qubit array in germanium}.
\bjtitle{Nature Communications}
\bvolume{16}(\bissue{1}),
\bfpage{10560}
(\byear{2025})
\doiurl{10.1038/s41467-025-65577-3}
\end{barticle}
\endbibitem

%%% 27
\bibitem[\protect\citeauthoryear{Bosco and Loss}{2021}]{bosco_fully_2021}
\begin{barticle}
\bauthor{\bsnm{Bosco}, \binits{S.}},
\bauthor{\bsnm{Loss}, \binits{D.}}:
\batitle{Fully {Tunable} {Hyperfine} {Interactions} of {Hole} {Spin} {Qubits} in {Si} and {Ge} {Quantum} {Dots}}.
\bjtitle{Physical Review Letters}
\bvolume{127}(\bissue{19}),
\bfpage{190501}
(\byear{2021})
\doiurl{10.1103/PhysRevLett.127.190501}
\end{barticle}
\endbibitem

%%% 28
\bibitem[\protect\citeauthoryear{Fischer et~al.}{2008}]{fischer_spin_2008}
\begin{barticle}
\bauthor{\bsnm{Fischer}, \binits{J.}},
\bauthor{\bsnm{Coish}, \binits{W.A.}},
\bauthor{\bsnm{Bulaev}, \binits{D.V.}},
\bauthor{\bsnm{Loss}, \binits{D.}}:
\batitle{Spin decoherence of a heavy hole coupled to nuclear spins in a quantum dot}.
\bjtitle{Physical Review B}
\bvolume{78}(\bissue{15}),
\bfpage{155329}
(\byear{2008})
\doiurl{10.1103/PhysRevB.78.155329}
\end{barticle}
\endbibitem

%%% 29
\bibitem[\protect\citeauthoryear{Venitucci et~al.}{2018}]{venitucci_electrical_2018}
\begin{barticle}
\bauthor{\bsnm{Venitucci}, \binits{B.}},
\bauthor{\bsnm{Bourdet}, \binits{L.}},
\bauthor{\bsnm{Pouzada}, \binits{D.}},
\bauthor{\bsnm{Niquet}, \binits{Y.-M.}}:
\batitle{Electrical manipulation of semiconductor spin qubits within the \$g\$-matrix formalism}.
\bjtitle{Physical Review B}
\bvolume{98}(\bissue{15}),
\bfpage{155319}
(\byear{2018})
\doiurl{10.1103/PhysRevB.98.155319}
\end{barticle}
\endbibitem

%%% 30
\bibitem[\protect\citeauthoryear{Tosato et~al.}{2026}]{tosato_crossbar_2026}
\begin{barticle}
\bauthor{\bsnm{Tosato}, \binits{A.}},
\bauthor{\bsnm{Elsayed}, \binits{A.}},
\bauthor{\bsnm{Poggiali}, \binits{F.}},
\bauthor{\bsnm{Stehouwer}, \binits{L.E.A.}},
\bauthor{\bsnm{Costa}, \binits{D.}},
\bauthor{\bsnm{Hudson}, \binits{K.L.}},
\bauthor{\bsnm{Degli~Esposti}, \binits{D.}},
\bauthor{\bsnm{Scappucci}, \binits{G.}}:
\batitle{A crossbar chip for benchmarking semiconductor spin qubits}.
\bjtitle{Nature Electronics}
(\byear{2026})
\doiurl{10.1038/s41928-026-01569-5}
\end{barticle}
\endbibitem

%%% 31
\bibitem[\protect\citeauthoryear{Bulaev and Loss}{2007}]{bulaev_electric_2007}
\begin{barticle}
\bauthor{\bsnm{Bulaev}, \binits{D.V.}},
\bauthor{\bsnm{Loss}, \binits{D.}}:
\batitle{Electric {Dipole} {Spin} {Resonance} for {Heavy} {Holes} in {Quantum} {Dots}}.
\bjtitle{Physical Review Letters}
\bvolume{98}(\bissue{9}),
\bfpage{097202}
(\byear{2007})
\doiurl{10.1103/PhysRevLett.98.097202}
\end{barticle}
\endbibitem

%%% 32
\bibitem[\protect\citeauthoryear{Shamim et~al.}{2026}]{shamim_electrical_2026}
\begin{botherref}
\oauthor{\bsnm{Shamim}, \binits{A.}},
\oauthor{\bsnm{Liles}, \binits{S.D.}},
\oauthor{\bsnm{Hillier}, \binits{J.}},
\oauthor{\bsnm{Huang}, \binits{J.Y.}},
\oauthor{\bsnm{Vorreiter}, \binits{I.}},
\oauthor{\bsnm{Chowdhury}, \binits{P.}},
\oauthor{\bsnm{Escott}, \binits{C.C.}},
\oauthor{\bsnm{Hudson}, \binits{F.E.}},
\oauthor{\bsnm{Lim}, \binits{W.H.}},
\oauthor{\bsnm{Chan}, \binits{K.W.}},
\oauthor{\bsnm{Rahman}, \binits{R.}},
\oauthor{\bsnm{Dzurak}, \binits{A.S.}},
\oauthor{\bsnm{Hamilton}, \binits{A.R.}}:
Electrical driving of hole spin states in planar silicon {MOS} device by g-matrix modulation.
arXiv.
arXiv:2603.02746 [cond-mat.mes-hall]
(2026).
\doiurl{10.48550/arXiv.2603.02746} .
\url{http://arxiv.org/abs/2603.02746}
\end{botherref}
\endbibitem

%%% 33
\bibitem[\protect\citeauthoryear{Park et~al.}{2025}]{park_passive_2025}
\begin{barticle}
\bauthor{\bsnm{Park}, \binits{J.}},
\bauthor{\bsnm{Jang}, \binits{H.}},
\bauthor{\bsnm{Sohn}, \binits{H.}},
\bauthor{\bsnm{Yun}, \binits{J.}},
\bauthor{\bsnm{Song}, \binits{Y.}},
\bauthor{\bsnm{Kang}, \binits{B.}},
\bauthor{\bsnm{Stehouwer}, \binits{L.E.A.}},
\bauthor{\bsnm{Esposti}, \binits{D.D.}},
\bauthor{\bsnm{Scappucci}, \binits{G.}},
\bauthor{\bsnm{Kim}, \binits{D.}}:
\batitle{Passive and active suppression of transduced noise in silicon spin qubits}.
\bjtitle{Nature Communications}
\bvolume{16}(\bissue{1}),
\bfpage{78}
(\byear{2025})
\doiurl{10.1038/s41467-024-55338-z}
\end{barticle}
\endbibitem

%%% 34
\bibitem[\protect\citeauthoryear{Yoneda et~al.}{2018}]{yoneda_quantum-dot_2018}
\begin{barticle}
\bauthor{\bsnm{Yoneda}, \binits{J.}},
\bauthor{\bsnm{Takeda}, \binits{K.}},
\bauthor{\bsnm{Otsuka}, \binits{T.}},
\bauthor{\bsnm{Nakajima}, \binits{T.}},
\bauthor{\bsnm{Delbecq}, \binits{M.R.}},
\bauthor{\bsnm{Allison}, \binits{G.}},
\bauthor{\bsnm{Honda}, \binits{T.}},
\bauthor{\bsnm{Kodera}, \binits{T.}},
\bauthor{\bsnm{Oda}, \binits{S.}},
\bauthor{\bsnm{Hoshi}, \binits{Y.}},
\bauthor{\bsnm{Usami}, \binits{N.}},
\bauthor{\bsnm{Itoh}, \binits{K.M.}},
\bauthor{\bsnm{Tarucha}, \binits{S.}}:
\batitle{A quantum-dot spin qubit with coherence limited by charge noise and fidelity higher than 99.9\%}.
\bjtitle{Nature Nanotechnology}
\bvolume{13}(\bissue{2}),
\bfpage{102}--\blpage{106}
(\byear{2018})
\doiurl{10.1038/s41565-017-0014-x}
\end{barticle}
\endbibitem

%%% 35
\bibitem[\protect\citeauthoryear{Massai et~al.}{2026}]{massai_engineering_2026}
\begin{botherref}
\oauthor{\bsnm{Massai}, \binits{L.}},
\oauthor{\bsnm{Hetényi}, \binits{B.}},
\oauthor{\bsnm{Kelly}, \binits{E.G.}},
\oauthor{\bsnm{Seidler}, \binits{I.}},
\oauthor{\bsnm{Tsoukalas}, \binits{K.}},
\oauthor{\bsnm{Aldeghi}, \binits{M.}},
\oauthor{\bsnm{Orekhov}, \binits{A.}},
\oauthor{\bsnm{Sommer}, \binits{L.}},
\oauthor{\bsnm{Pita-Vidal}, \binits{M.}},
\oauthor{\bsnm{Lüpke}, \binits{U.v.}},
\oauthor{\bsnm{Paredes}, \binits{S.}},
\oauthor{\bsnm{Bedell}, \binits{S.W.}},
\oauthor{\bsnm{Schupp}, \binits{F.J.}},
\oauthor{\bsnm{Mergenthaler}, \binits{M.}},
\oauthor{\bsnm{Salis}, \binits{G.}},
\oauthor{\bsnm{Fuhrer}, \binits{A.}},
\oauthor{\bsnm{Harvey-Collard}, \binits{P.}}:
Engineering two-qubit gates via anisotropic exchange in germanium spin qubits.
arXiv.
arXiv:2608.16716 [cond-mat.mes-hall]
(2026).
\doiurl{10.48550/arXiv.2608.16716} .
\url{http://arxiv.org/abs/2608.16716}
\end{botherref}
\endbibitem

%%% 36
\bibitem[\protect\citeauthoryear{Yu et~al.}{2026}]{yu_optimising_2026}
\begin{barticle}
\bauthor{\bsnm{Yu}, \binits{C.X.}},
\bauthor{\bsnm{Straaten}, \binits{B.}},
\bauthor{\bsnm{Ivlev}, \binits{A.S.}},
\bauthor{\bsnm{John}, \binits{V.}},
\bauthor{\bsnm{Crielaard}, \binits{D.R.}},
\bauthor{\bsnm{Oosterhout}, \binits{S.D.}},
\bauthor{\bsnm{Stehouwer}, \binits{L.E.A.}},
\bauthor{\bsnm{Borsoi}, \binits{F.}},
\bauthor{\bsnm{Scappucci}, \binits{G.}},
\bauthor{\bsnm{Veldhorst}, \binits{M.}}:
\batitle{Optimising germanium hole spin qubits with a room-temperature magnet}.
\bjtitle{Communications Physics}
\bvolume{9}(\bissue{1}),
\bfpage{272}
(\byear{2026})
\doiurl{10.1038/s42005-026-02634-3}
\end{barticle}
\endbibitem

%%% 37
\bibitem[\protect\citeauthoryear{{Bluefors Oy}}{2026}]{bluefors_ld}
\begin{botherref}
\oauthor{\bsnm{{Bluefors Oy}}}:
{LD} Dilution Refrigerator Measurement System.
\url{https://bluefors.com/products/dilution-refrigerator-measurement-systems/ld-dilution-refrigerator-measurement-system/}.
Accessed: 2026-11-30
(2026)
\end{botherref}
\endbibitem

%%% 38
\bibitem[\protect\citeauthoryear{{Qblox B.V.}}{2026}]{qblox_cluster}
\begin{botherref}
\oauthor{\bsnm{{Qblox B.V.}}}:
Cluster: Qubit Control Module (QCM) and Qubit Readout Module (QRM).
\url{https://qblox.com/product/qubit-control-module}.
Accessed: 2026-11-30
(2026)
\end{botherref}
\endbibitem

%%% 39
\bibitem[\protect\citeauthoryear{{Cosmic Microwave Technology, Inc.}}{2026}]{cmt_ba1}
\begin{botherref}
\oauthor{\bsnm{{Cosmic Microwave Technology, Inc.}}}:
{CMT-BA1} Cryogenic Low-Noise Amplifier.
\url{https://everythingrf.com/products/microwave-rf-amplifiers/cosmic-microwave-technology-inc/567-1897-cmt-ba1}.
Accessed: 2026-11-30
(2026)
\end{botherref}
\endbibitem

%%% 40
\bibitem[\protect\citeauthoryear{{American Magnetics, Inc.}}{2026}]{ami_vector_magnet}
\begin{botherref}
\oauthor{\bsnm{{American Magnetics, Inc.}}}:
Multi-Axis (2-axis and 3-axis) Superconducting Vector Magnets.
\url{https://americanmagnetics.com/multi_axis.php}.
Accessed: 2026-11-30
(2026)
\end{botherref}
\endbibitem

%%% 41
\bibitem[\protect\citeauthoryear{Eble et~al.}{2009}]{eble_hole--nuclear_2009}
\begin{barticle}
\bauthor{\bsnm{Eble}, \binits{B.}},
\bauthor{\bsnm{Testelin}, \binits{C.}},
\bauthor{\bsnm{Desfonds}, \binits{P.}},
\bauthor{\bsnm{Bernardot}, \binits{F.}},
\bauthor{\bsnm{Balocchi}, \binits{A.}},
\bauthor{\bsnm{Amand}, \binits{T.}},
\bauthor{\bsnm{Miard}, \binits{A.}},
\bauthor{\bsnm{Lemaître}, \binits{A.}},
\bauthor{\bsnm{Marie}, \binits{X.}},
\bauthor{\bsnm{Chamarro}, \binits{M.}}:
\batitle{Hole--{Nuclear} {Spin} {Interaction} in {Quantum} {Dots}}.
\bjtitle{Physical Review Letters}
\bvolume{102}(\bissue{14}),
\bfpage{146601}
(\byear{2009})
\doiurl{10.1103/PhysRevLett.102.146601}
\end{barticle}
\endbibitem

%%% 42
\bibitem[\protect\citeauthoryear{Merkulov et~al.}{2002}]{merkulov_electron_2002}
\begin{barticle}
\bauthor{\bsnm{Merkulov}, \binits{I.A.}},
\bauthor{\bsnm{Efros}, \binits{A.L.}},
\bauthor{\bsnm{Rosen}, \binits{M.}}:
\batitle{Electron spin relaxation by nuclei in semiconductor quantum dots}.
\bjtitle{Physical Review B}
\bvolume{65}(\bissue{20}),
\bfpage{205309}
(\byear{2002})
\doiurl{10.1103/PhysRevB.65.205309}
\end{barticle}
\endbibitem

%%% 43
\bibitem[\protect\citeauthoryear{Michal et~al.}{2021}]{michal_longitudinal_2021}
\begin{barticle}
\bauthor{\bsnm{Michal}, \binits{V.P.}},
\bauthor{\bsnm{Venitucci}, \binits{B.}},
\bauthor{\bsnm{Niquet}, \binits{Y.-M.}}:
\batitle{Longitudinal and transverse electric field manipulation of hole spin-orbit qubits in one-dimensional channels}.
\bjtitle{Physical Review B}
\bvolume{103}(\bissue{4}),
\bfpage{045305}
(\byear{2021})
\doiurl{10.1103/PhysRevB.103.045305}
\end{barticle}
\endbibitem

\end{thebibliography}
\end{document}

\title[Supplementary Information]{Supplementary Information:
Common decoherence sweet-spots in hole spin qubits with aligned quantization axes}

\author[1]{\fnm{Federico} \sur{Poggiali}}
\author[1]{\fnm{Marion} \sur{Bassi}}
\author[2]{\fnm{Cornelius} \sur{Carlsson}}
\author[1]{\fnm{Dario} \sur{Denora}}
\author[1]{\fnm{Lucas E. A.} \sur{Stehouwer}}
\author[1]{\fnm{Davide} \sur{Costa}}
\author[1]{\fnm{Davide} \sur{Degli Esposti}}
\author[1]{\fnm{Menno} \sur{Veldhorst}}
\author[1]{\fnm{Asser} \sur{Elsayed}}
\author*[1]{\fnm{Giordano} \sur{Scappucci}}\email{g.scappucci@tudelft.nl}

\affil[1]{\orgdiv{QuTech and Kavli Institute of Nanoscience}, \orgname{Delft University of Technology}, 
\orgaddress{\street{Lorentzweg 1}, \postcode{2628 CJ} \city{Delft}, \country{The Netherlands}}}
\affil[2]{\orgdiv{Department of Engineering Science}, \orgname{University of Oxford}, 
\orgaddress{\postcode{OX1 3PJ} \city{Oxford}, \country{United Kingdom}}}

\maketitle

\tableofcontents
\clearpage

% =========================================================================
\section{Double dot charge stability and Pauli spin blockade}
\label{sec:supp_psb}
\begin{figure}[h]
    \centering
    \includegraphics[width=\linewidth]{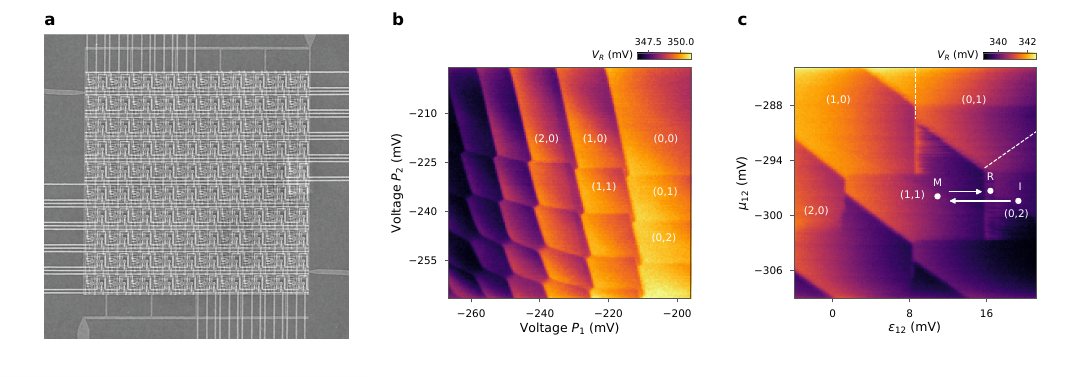}
    \caption{\textbf{Device architecture and charge stability.}
        \textbf{a}, SEM image of a QARPET cross-bar device nominally identical to the one used in this study. Operation of such QARPET device is detailed in \cite{tosato_crossbar_2026}\textbf{b}, Charge stability diagram of the double quantum dot
        accumulated under plunger gates $P_1$ and $P_2$, measured in RF-reflectometry via the response of the sensing dot voltage $V_\mathrm{R}$. Charge occupations $(N_1, N_2)$ denote the number of holes in each dot. \textbf{c}, Charge stability diagram near the $(1,1)$-$(0,2)$ inter-dot transition, plotted in the virtual gate coordinates $\varepsilon_{12} = (V_{P_1} - V_{P_2})/2$ and $\mu_{12} = (V_{P_1} + V_{P_2})/2$, which control the detuning between the two dots and their common electrochemical potential. White points indicate the configuration used in the Pauli spin-blockade (PSB) sequence: initialization in the $(0,2)$ singlet ($\mathrm{I}$), manipulation in $(1,1)$  ($\mathrm{M}$), and readout at $\mathrm{R}$ inside the blockaded region.}
    \label{fig:S1}
\end{figure}

All measurements are performed on a double quantum dot formed under the
plunger gates $P_1$ and $P_2$ of a single tile of a crossbar device presented (Supplementary Fig.~\ref{fig:S1}a). The pair is operated in single-hole regime and spin blockade is performed at the $(1,1)$-$(0,2)$ inter-dot transition and depicted in Supplementary Fig.~\ref{fig:S1}b,c (respectively).

\clearpage
% =========================================================================
\section{Larmor frequency tracking and \ensuremath{g}-tensor reconstruction}
\label{sec:supp_gtensor}
The $g$-tensor reconstruction described in the Methods relies on tracking the resonance frequency of $Q_1$ and $Q_2$ as a function of the magnetic field direction $\hat{\mathbf{b}}(\theta_{\mathbf{B}},\phi_{\mathbf{B}})$. The respective Larmor frequencies are obtained from the spectroscopy shown in Supplementary Fig. \ref{fig:S2}a-d. The fit uses every resonance peak found on the two tracked lines (180 for $Q_1$ and 178 for $Q_2$). The agreement between the extracted $g^*(\hat{\mathbf{b}})$ and the fitted $\mathbf{g}_{\text{LAB}}$ is shown along several cross sections of the tensor in Supplementary Fig. \ref{fig:S2}e-l.
\begin{figure}[h]
    \centering
    \includegraphics[width=\linewidth]{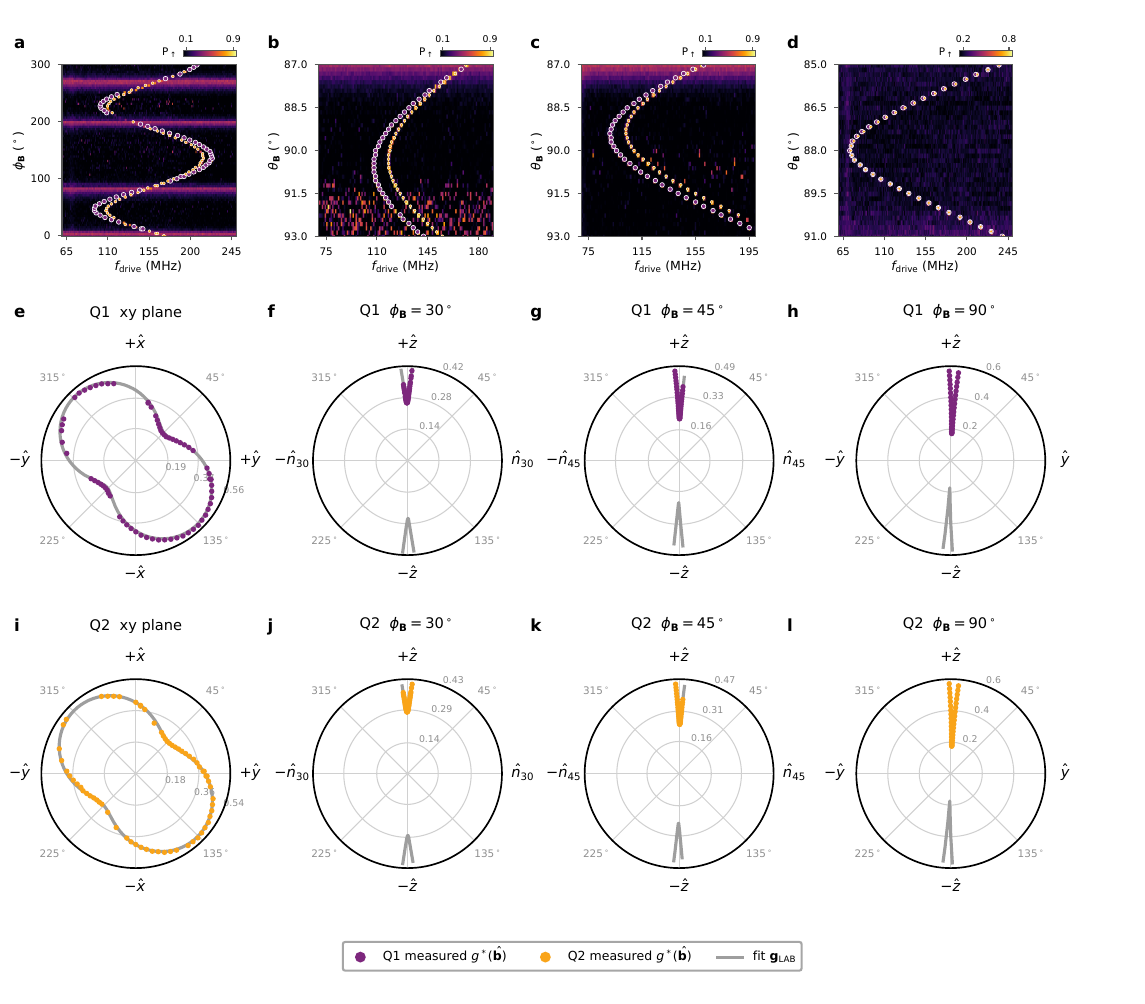}
    \caption{\textbf{Larmor frequency tracking and $g$-tensor cross sections.}
    \textbf{a--d} Spin-up probability $P_{\uparrow}$ as a function of drive
    frequency $f_\mathrm{drive}$ and magnetic field orientation
    $\hat{\mathbf{b}}(\theta_{\mathbf{B}},\phi_{\mathbf{B}})$, at fixed
    $\lvert\mathbf{B}\rvert = 30\,\mathrm{mT}$. \textbf{a} Azimuthal scan of $\phi_{\mathbf{B}}$ at
    fixed $\theta_{\mathbf{B}} = 90^\circ$. \textbf{b--d} Polar scans of
    $\theta_{\mathbf{B}}$ at fixed $\phi_{\mathbf{B}} = 30^\circ$ (b),
    $45^\circ$ (c), and $90^\circ$ (d). The two resonance branches correspond
    to $Q_1$ (purple) and $Q_2$ (orange).
    \textbf{e--l} Cross sections of the fitted $\mathbf{g}_{\text{LAB}}$ for
    $Q_1$ (e--h) and $Q_2$ (i--l), comparing the extracted
    $g^*(\hat{\mathbf{b}})$ (points) with the fit (grey line). The different panels
    show: the in-plane $x$--$y$ section of the laboratory frame (e, i) and the
    vertical sections at $\phi_{\mathbf B} = 30^\circ$ (f, j), $45^\circ$ (g, k), and
    $90^\circ$ (h, l).}
    \label{fig:S2}
\end{figure}

\clearpage
% =========================================================================
\section{Measured tensors}
\label{sec:tensors}
 
The Zeeman tensors, reconstructed from the fit in Fig \ref{fig:S2} are defined by the matrices:
\begin{equation*}
    \mathbf{G}_{Q_1} =
    \begin{pmatrix*}[r]
        0.171 & -0.113 & 2.679 \\
        -0.113 & 0.159 & -3.661 \\
        2.679 & -3.661 & 103.454
    \end{pmatrix*},
    \label{eq:G-Q1}
\end{equation*}
\begin{equation*}
    \mathbf{G}_{Q_2} =
    \begin{pmatrix*}[r]
        0.164 & -0.095 & 2.451 \\
        -0.095 & 0.159 & -3.661 \\
        2.451 & -3.661 & 104.179
    \end{pmatrix*}.
    \label{eq:G-Q2}
\end{equation*}
Both tensors are dimensionless and symmetric by construction, so only the six
independent components are distinct. 
From these measured tensors, the values of the principal components $g_{x'}$, $g_{y'}$, $g_{z'}$ and  ZYZ Euler angles $(\phi,\theta,\zeta)$ and are extracted for $Q_1$ and $Q_2$. 

While the qubits here are in a strained Ge/SiGe heterostructure grown on a Ge wafer, we report for comparison with the literature in Supplementary Table \ref{tab:Siwafer} the values of $g_{x'}$, $g_{y'}$,$g_{z'},\phi,\theta,\zeta$ for neighbouring qubits in strained Ge/SiGe heterostructures grown on a Si wafer \cite{hendrickx_sweet-spot_2024,seidler_spatial_2025,massai_2026,orekhov_2026,kelly_2026}. From these values we calculate and report also the maximum angle $\gamma_\mathrm{max}$ between the quantization axes of the two qubit pairs over all magnetic-field orientations.

\begin{table*}[t]
\centering
\caption{Principal $g$-factors $g_{x'}$, $g_{y'}$, $g_{z'}$ and ZYZ Euler angles $(\phi,\theta,\zeta)$ of the $g$-tensors of qubit pairs in Ge/SiGe heterostructures, together with the maximum angle $\gamma_\mathrm{max}$ between the quantization axes of the two qubits over all magnetic-field orientations. Pairs 1--13 are in heterostructures grown on Si wafers; pair 14 (this work) is in a heterostructure grown on a Ge wafer.}

\begin{tabular}{llccccccc l}
\hline\hline
Pair & Qubit & $g_{x'}$ & $g_{y'}$ & $g_{z'}$ & $\phi$ ($^\circ$) & $\theta$ ($^\circ$) & $\zeta$ ($^\circ$) & $\gamma_\mathrm{max}$ ($^\circ$) & Ref. \\
\hline
\multirow{2}{*}{1}   & $Q_1$ & 0.060 & 0.395 & 11.26 & 2.5    & 2.541 & $-5.5$  & \multirow{2}{*}{130.4} & \multirow{2}{*}{\cite{hendrickx_sweet-spot_2024}} \\
                    & $Q_2$ & 0.061 & 0.360 & 10.95 & $-10.3$ & 1.147 & 9.0     & & \\[2pt]
\multirow{2}{*}{2}   & A$_\mathrm{QD1}$ & 0.342 & 1.025 & 10.66 & 21.3  & 2.99  & 95.8  & \multirow{2}{*}{30.0}  & \multirow{2}{*}{\cite{seidler_spatial_2025}} \\
                    & A$_\mathrm{QD2}$ & 0.415 & 0.846 & 10.75 & $-20.5$ & 1.62  & 146.1 & & \\[2pt]
\multirow{2}{*}{3}   & A$_\mathrm{QD4}$ & 0.148 & 0.514 & 11.77 & $-30.3$ & 0.661 & 176.8 & \multirow{2}{*}{104.1} & \multirow{2}{*}{\cite{seidler_spatial_2025}} \\
                    & A$_\mathrm{QD5}$ & 0.001 & 0.418 & 11.25 & $-21.1$ & 0.423 & 161.1 & & \\[2pt]
\multirow{2}{*}{4}   & A$_\mathrm{QD6}$ & 0.163 & 0.536 & 11.18 & 143.8 & 0.502 & 169.8 & \multirow{2}{*}{39.6}  & \multirow{2}{*}{\cite{seidler_spatial_2025}} \\
                    & A$_\mathrm{QD7}$ & 0.069 & 0.359 & 10.59 & 128.6 & 0.758 & 180.0 & & \\[2pt]
\multirow{2}{*}{5}   & B$_\mathrm{QD1}$ & 0.122 & 0.248 & 10.64 & 129.7 & 0.678 & 28.5  & \multirow{2}{*}{53.3}  & \multirow{2}{*}{\cite{seidler_spatial_2025}} \\
                    & B$_\mathrm{QD2}$ & 0.071 & 0.262 & 10.70 & 151.5 & 1.075 & 8.5   & & \\[2pt]
\multirow{2}{*}{6}   & B$_\mathrm{QD2}$ & 0.071 & 0.262 & 10.70 & 151.5 & 1.075 & 8.5   & \multirow{2}{*}{76.5}  & \multirow{2}{*}{\cite{seidler_spatial_2025}} \\
                    & B$_\mathrm{QD3}$ & 0.064 & 0.396 & 10.73 & 119.9 & 1.169 & 66.8  & & \\[2pt]
\multirow{2}{*}{7}   & B$_\mathrm{QD3}$ & 0.064 & 0.396 & 10.73 & 119.9 & 1.169 & 66.8  & \multirow{2}{*}{89.5}  & \multirow{2}{*}{\cite{seidler_spatial_2025}} \\
                    & B$_\mathrm{QD4}$ & 0.096 & 0.444 & 11.03 & 60.6  & 0.544 & 120.0 & & \\[2pt]
\multirow{2}{*}{8}   & B$_\mathrm{QD3}$ & 0.064 & 0.396 & 10.73 & 119.9 & 1.169 & 66.8  & \multirow{2}{*}{84.9}  & \multirow{2}{*}{\cite{seidler_spatial_2025}} \\
                    & B$_\mathrm{QD6}$ & 0.087 & 0.400 & 10.27 & 135.5 & 1.470 & 79.7  & & \\[2pt]
\multirow{2}{*}{9}   & B$_\mathrm{QD4}$ & 0.096 & 0.444 & 11.03 & 60.6  & 0.544 & 120.0 & \multirow{2}{*}{35.7}  & \multirow{2}{*}{\cite{seidler_spatial_2025}} \\
                    & B$_\mathrm{QD5}$ & 0.115 & 0.468 & 10.82 & 71.4  & 0.826 & 97.8  & & \\[2pt]
\multirow{2}{*}{10}  & B$_\mathrm{QD6}$ & 0.087 & 0.400 & 10.27 & 135.5 & 1.470 & 79.7  & \multirow{2}{*}{42.2}  & \multirow{2}{*}{\cite{seidler_spatial_2025}} \\
                    & B$_\mathrm{QD7}$ & 0.148 & 0.502 & 10.63 & 149.7 & 1.702 & 65.6  & & \\[2pt]
\multirow{2}{*}{11}  & $Q_1$ & 0.054 & 0.287 & 12.22 & 20.3  & 0.434 & 16.9    & \multirow{2}{*}{103.7} & \multirow{2}{*}{\cite{massai_2026}} \\
                    & $Q_2$ & 0.017 & 0.202 & 11.36 & 60.6  & 0.812 & $-14.4$ & & \\[2pt]
\multirow{2}{*}{12}  & QD$_1$ & 0.440 & 0.063 & 11.45 & 158.7 & 1.944 & $-25.7$ & \multirow{2}{*}{93.0}  & \multirow{2}{*}{\cite{orekhov_2026}} \\
                    & QD$_2$ & 0.814 & 0.238 & 11.04 & 171.4 & 3.68  & $-20.3$ & & \\[2pt]
\multirow{2}{*}{13}  & $Q_1$ & 0.030 & 0.400 & 12.40 & $-169.6$ & 0.179 & 1.6 & \multirow{2}{*}{127.8} & \multirow{2}{*}{\cite{kelly_2026}} \\
                    & $Q_2$ & 0.030 & 0.370 & 12.50 & 19.7  & 0.381 & 0.2     & & \\
\hline
\multirow{2}{*}{14}  & $Q_1$ & 0.325 & 0.159 & 10.18 & $-53.8$ & 2.513 & 40.7 & \multirow{2}{*}{6.9}   & \multirow{2}{*}{This work} \\
                    & $Q_2$ & 0.328 & 0.170 & 10.22 & $-56.2$ & 2.423 & 49.9 & & \\
\hline\hline
\end{tabular}
\label{tab:Siwafer}
\end{table*}

\clearpage
% =========================================================================
\section{Modulations of \ensuremath{g}-tensor and rotation of the principal magnetic axes}
\label{sec:decomposition}
The tensors $\mathbf{G}'_i = \partial\mathbf{G}/\partial V_i$ describe the first-order electrical response of the qubit, which quantify the effect of voltage modulations from a certain gate (in the laboratory frame). As for the Zeeman tensor $\mathbf{G}$, each is specified by six independent components, and these encode two distinct mechanisms: reshaping and rotation. The former accounts for changes in the dot confinement and how they translate into the magnitudes of the principal $g$-factors. The latter describes how the gate reorients the principal magnetic axes with respect to the crystallographic axes. \cite{venitucci_electrical_2018, michal_longitudinal_2021, mauro_geometry_2024}. 

The corresponding derivatives with
respect to the four gate voltages (V$^{-1}$) are for $Q_1$
\begin{equation*}
    \frac{\partial\mathbf{G}_{Q_1}}{\partial V_{P_1}} =
    \begin{pmatrix*}[r]
        -0.1342 & -0.0532 & 2.2064 \\
        -0.0532 & 0.2531 & -2.7686 \\
        2.2064 & -2.7686 & 130.2287
    \end{pmatrix*},
    \qquad
    \frac{\partial\mathbf{G}_{Q_1}}{\partial V_{P_2}} =
    \begin{pmatrix*}[r]
        0.1849 & -0.0198 & -0.7803 \\
        -0.0198 & -0.1256 & 1.4011 \\
        -0.7803 & 1.4011 & -51.5157
    \end{pmatrix*},
\end{equation*}
\begin{equation*}
    \frac{\partial\mathbf{G}_{Q_1}}{\partial V_{B_2}} =
    \begin{pmatrix*}[r]
        0.2629 & 0.0497 & -1.2837 \\
        0.0497 & -0.2440 & 1.8731 \\
        -1.2837 & 1.8731 & -55.8511
    \end{pmatrix*},
    \qquad
    \frac{\partial\mathbf{G}_{Q_1}}{\partial V_{B_1}} =
    \begin{pmatrix*}[r]
        -0.0213 & 0.0103 & -1.1296 \\
        0.0103 & -0.0890 & 0.3680 \\
        -1.1296 & 0.3680 & -20.3977
    \end{pmatrix*},
\end{equation*}
and for $Q_2$
\begin{equation*}
    \frac{\partial\mathbf{G}_{Q_2}}{\partial V_{P_1}} =
    \begin{pmatrix*}[r]
        0.0605 & -0.0078 & -1.3918 \\
        -0.0078 & -0.0917 & 0.6997 \\
        -1.3918 & 0.6997 & -77.9162
    \end{pmatrix*},
    \qquad
    \frac{\partial\mathbf{G}_{Q_2}}{\partial V_{P_2}} =
    \begin{pmatrix*}[r]
        0.0168 & 0.0153 & 2.1192 \\
        0.0153 & 0.1735 & -2.2794 \\
        2.1192 & -2.2794 & 151.6242
    \end{pmatrix*},
\end{equation*}
\begin{equation*}
    \frac{\partial\mathbf{G}_{Q_2}}{\partial V_{B_2}} =
    \begin{pmatrix*}[r]
        0.0265 & -0.0095 & -2.1602 \\
        -0.0095 & -0.0840 & 1.1543 \\
        -2.1602 & 1.1543 & -127.0335
    \end{pmatrix*},
    \qquad
    \frac{\partial\mathbf{G}_{Q_2}}{\partial V_{B_1}} =
    \begin{pmatrix*}[r]
        -0.0053 & -0.0027 & -0.0599 \\
        -0.0027 & 0.0318 & 0.5313 \\
        -0.0599 & 0.5313 & -12.3098
    \end{pmatrix*}.
\end{equation*}

\subsection{Derivation}
Considering a dot whose confinement potential is affected by the gate voltage $V_i$, we can rewrite the reconstructed Zeeman tensor as:
\begin{equation}
    \mathbf{G}(V_i) = \mathbf{R}(V_i)\,\mathbf{D}(V_i)\,\mathbf{R}^{\top}(V_i),
    \qquad
    \mathbf{D} = \operatorname{diag}\!\big(g_{x'}^{2}, g_{y'}^{2},
    g_{z'}^{2}\big),
    \label{eq:spectral}
\end{equation}
where both $\mathbf{R}$ and $\mathbf{D}$ depend on such voltage. Because $\mathbf{R}$ must stay orthogonal as $V_i$ is varied, differentiating $\mathbf{R}^{\top}\mathbf{R} = \mathbbm{1}$ can be expressed in the form
\begin{equation}
    \frac{\partial \mathbf{R}}{\partial V_i}
    = \mathbf{R}\,\boldsymbol{\Omega}^{i},
    \qquad
    \big(\boldsymbol{\Omega}^{i}\big)^{\top} = -\boldsymbol{\Omega}^{i},
    \label{eq:omega}
\end{equation}
with $\boldsymbol{\Omega}^{i}$ antisymmetric. Differentiating Eq.~\eqref{eq:spectral} and inserting Eq.~\eqref{eq:omega} gives
\begin{equation}
    \mathbf{G}'_i = \mathbf{R}\Big(\mathbf{D}'_i
    + \big[\boldsymbol{\Omega}^{i}, \mathbf{D}\big]\Big)\mathbf{R}^{\top},
    \qquad
    \mathbf{D}'_i = \frac{\partial \mathbf{D}}{\partial V_i}.
    \label{eq:split}
\end{equation}
The commutator takes the form $[\boldsymbol{\Omega}^{i},\mathbf{D}]_{\mu\nu} =
\Omega^{i}_{\mu\nu}\,(g_{\nu}^{2} - g_{\mu}^{2})$ with $\mu, \nu \in \{x', y', z'\}$. We can observe that the two terms in brackets have a complementary structure: $\mathbf{D}'_i$ is diagonal, while the commutator entries vanish on the diagonal ($\mu = \nu$). Projecting $\mathbf{G}'_i$ onto the quantum dot frame defined by $\mathbf{G}$, defining $\mathbf{G}'^{\,\text{QD}}_i = \mathbf{R}^{\top}\mathbf{G}'_i\mathbf{R}$, we are therefore able to separate the two contributions of reshaping and rotation, since they occupy the diagonal and the off-diagonal blocks respectively. Effectively, the introduction of $\boldsymbol{\Omega}^{i}$ is a tool for isolating the rotational part of the response; it generates a rigid reorientation of the principal magnetic axes and does not describe any change in the magnitudes of the principal $g$-factors. 
 
We can extract by inversion the derivatives of the principal $g$-factors, which
represent the reshaping,
\begin{equation}
    \big(\mathbf{G}'^{\,\text{QD}}_i\big)_{\mu\mu}
    = 2\, g_{\mu}\,\frac{\partial g_{\mu}}{\partial V_i}
    \qquad \Longleftrightarrow \qquad
    \frac{\partial g_{\mu}}{\partial V_i}
    = \frac{\big(\mathbf{G}'^{\,\text{QD}}_i\big)_{\mu\mu}}
           {2\, g_{\mu}},
    \label{eq:components}
\end{equation}
while the rotation generated about the different Cartesian axes follows from the
off-diagonal entries,
\begin{equation}
    \big(\mathbf{G}'^{\,\text{QD}}_i\big)_{\mu\nu}
    = \Omega^{i}_{\mu\nu}\,\big(g_{\nu}^{2} - g_{\mu}^{2}\big)
    \qquad \Longleftrightarrow \qquad
    \Omega^{i}_{\mu\nu}
    = \frac{\big(\mathbf{G}'^{\,\text{QD}}_i\big)_{\mu\nu}}
           {g_{\nu}^{2} - g_{\mu}^{2}}
    \quad (\mu \neq \nu).
    \label{eq:offdiag}
\end{equation}
We can now define the rotations about the principal axes as
\begin{equation}
    \omega^{i}_{x'} = -\Omega^{i}_{y'z'}, \qquad
    \omega^{i}_{y'} = \phantom{-}\Omega^{i}_{x'z'}, \qquad
    \omega^{i}_{z'} = -\Omega^{i}_{x'y'},
    \label{eq:axial}
\end{equation}
whose components give the angular velocity of the principal magnetic axes per unit gate voltage, in rad\,V$^{-1}$. Rotations about $z'$ reorient the two in-plane principal axes, while rotations about $x'$ or $y'$ tilt $z'$ away from the growth direction. Equations~\eqref{eq:components} and \eqref{eq:offdiag} give the reshaping and rotation terms of Ref.~\cite{mauro_geometry_2024} explicitly.

Additionally, we can express the rotation in terms of the Euler angles. Differentiating $\mathbf{R} = \mathbf{R}_z(\phi)\mathbf{R}_y(\theta) \mathbf{R}_z(\zeta)$ and collecting each elementary rotation about its own axis in the principal frame gives $\omega^{i}_{x'} = -\dot\phi\sin\theta\cos\zeta + \dot\theta\sin\zeta$, $\omega^{i}_{y'} = \dot\phi\sin\theta\sin\zeta + \dot\theta\cos\zeta$ and $\omega^{i}_{z'} = \dot\phi\cos\theta + \dot\zeta$. These invert to
\begin{equation}
    \frac{\partial\theta}{\partial V_i}
        = \omega^{i}_{x'}\sin\zeta + \omega^{i}_{y'}\cos\zeta,
    \quad
    \frac{\partial\phi}{\partial V_i}
        = \frac{\omega^{i}_{y'}\sin\zeta - \omega^{i}_{x'}\cos\zeta}
               {\sin\theta},
    \quad
    \frac{\partial\zeta}{\partial V_i}
        = \omega^{i}_{z'} - \frac{\partial\phi}{\partial V_i}\cos\theta .
    \label{eq:euler-invert}
\end{equation}

Because $\theta$ is small, $\partial\phi/\partial V_i$ and
$\partial\zeta/\partial V_i$ are not well defined, therefore we do not report them.
\newpage
\subsection{Modulation rates}

Supplementary~Table~\ref{tab:rates} lists the modulation rates obtained from the eight
measured $\mathbf{G}'_i$. Because the principal $g$-factors differ by two orders
of magnitude, the $g$-factor rates are reported fractionally, $g_{\alpha}^{-1}\,\partial g_{\alpha}/\partial V_i$.

\begin{table}[!h]
\centering
\caption{Decomposition of the measured $\mathbf{G}'_i$ into fractional $g$-factor modulation rates and rotation rates, expressed in the principal frame of each qubit}
\label{tab:rates}
\begin{tabular}{
  l l
  S[table-format=-1.3] S[table-format=-1.3] S[table-format=-1.3]
  S[table-format=-2.1] S[table-format=-2.1] S[table-format=-4.0]
  S[table-format=-2.1]}
\toprule
& & \multicolumn{3}{c}{$g_{\alpha}^{-1}\,\partial g_{\alpha}/\partial V_i$ (V$^{-1}$)}
  & \multicolumn{3}{c}{$\boldsymbol{\omega}^{i}$ (mrad\,V$^{-1}$)}
  & {$\partial\theta/\partial V_i$} \\
\cmidrule(lr){3-5} \cmidrule(lr){6-8}
& gate & {$x'$} & {$y'$} & {$z'$}
       & {$\omega_{x'}$} & {$\omega_{y'}$} & {$\omega_{z'}$}
       & {(mrad\,V$^{-1}$)} \\
\midrule
$Q_1$ & $P_1$ & -0.623 &  3.774 &  0.628 & -14.7 & -15.0 & -1297 & -21.0 \\
      & $P_2$ &  0.910 & -1.833 & -0.249 &   2.7 &   6.2 &   363 &   6.5 \\
      & $B_2$ &  1.253 & -3.049 & -0.270 &   0.5 &   1.8 &  1372 &   1.7 \\
      & $B_1$ &  0.127 & -1.817 & -0.099 &   4.6 &  -4.9 &    77 &  -0.7 \\
\midrule
$Q_2$ & $P_1$ &  0.381 & -2.377 & -0.373 &  18.9 &   6.4 &   199 &  18.6 \\
      & $P_2$ & -0.002 &  3.480 &  0.726 & -27.5 & -17.0 &   -53 & -32.0 \\
      & $B_2$ &  0.263 & -2.734 & -0.608 &  30.6 &  11.4 &   208 &  30.8 \\
      & $B_1$ & -0.033 &  0.889 & -0.059 &  -1.2 &   2.1 &  -176 &   0.5 \\
\bottomrule
\end{tabular}
\end{table}

\subsubsection{Reshaping and Rotation observations}

From our results we see that the modulation from every gate produces a squeezing, since the two in-plane $g$-factor rates carry opposite signs; physically, this means that one grows while the other shrinks \cite{martinez_variability_2022, mauro_geometry_2024}. From this analysis it results that no gate produces an isotropic deformation, and this possibly follows from the geometry of the tile: the confinement along $y$ is set by the screening gates, which are held fixed, while the confinement along $x$ is controlled by the plungers and barriers that we modulate. Another aspect worth mentioning are the modulations that $P_2$ produces when acting on $Q_2$, for which the $x'$ rate is extremely small (consistent with zero), possibly because $Q_2$ is more relaxed than $Q_1$ if we look at the device geometry. The signs of the $z'$ rates also follow a systematic pattern: for both qubits, the plunger of the dot itself is the only gate producing a positive rate, with all remaining gates producing negative ones. This pattern confirms the electrostatic signature observed in \cite{john_robust_2025}, where by looking at the sign of the LSES it is possible to understand where our spins are located.
\\
\\
Overall, the rotational rates are small: our gates act on the qubits predominantly by reshaping the confinement rather than by reorienting the magnetic frame. The relative weight of the two channels is given by $|G'_{i,xz}|/|G'_{i,zz}|$, which compares the off-diagonal component generated by a tilt of the principal axes with the diagonal component describing a change of the hard-axis $g$-factor. Calculations for a Ge/SiGe heterostructure subject only to the uniform biaxial strain of the quantum well place this ratio at $\sim 10\,\%$, whereas including the inhomogeneous shear strains that develop beneath the gates on cool-down raises it to order unity \cite{abadillo-uriel_hole-spin_2023, mauro_geometry_2024}. We obtain $0.5$–$5.5\,\%$ across all eight gate-qubit combinations, suggesting that they both experience an homogeneous strain over the 200 nm distance that separates them.

\begin{table}[h]
\centering
\caption{Ratio $|G'_{i,xz}|/|G'_{i,zz}|$ for both qubits and all four gates reported in percentage}
\label{tab:strainratio}
\begin{tabular}{lcccc}
\hline\hline
 & $P_1$ & $P_2$ & $B_2$ & $B_1$ \\
\hline
$Q_1$ & 1.69 & 1.51 & 2.30 & 5.54 \\
$Q_2$ & 1.79 & 1.40 & 1.70 & 0.49 \\
\hline\hline
\end{tabular}
\end{table}

\newpage

\section{Dephasing and extraction of the gate voltage fluctuations}
\label{sec:supp_dephasing}
Larmor frequency fluctuations arise mainly through two channels: electrically, via the dependence of the $g$-tensor on the confining potential, quantified by the longitudinal spin-electric susceptibility (LSES) \cite{michal_longitudinal_2021, piot_single_2022, mauro_geometry_2024, bassi_optimal_2026}, and magnetically, via the hyperfine coupling to the $^{73}$Ge nuclear spin bath \cite{fischer_spin_2008, eble_hole--nuclear_2009, bosco_fully_2021}. Both are anisotropic, so the field orientation sets their relative weight.
Since a comprehensive model that captures both contributions is still lacking, we assess them separately in the following two subsections. In the first, we relate the measured $T_2^*$ to the hyperfine coupling through the projection $n_{z'}$. In the second, we model the charge-noise contribution to extract the effective gate-voltage fluctuations and discuss the limitations of treating the two contributions independently.

\subsection{Coherence dependence on the out plane component}

To show the role of the nuclear bath, we compute for each measured field orientation the projection $n_{z'} = \hat{\mathbf n}\cdot\hat{\mathbf z}'$ of the quantization axis onto the principal axis $\hat{\mathbf z}'$.
The maps in Supplementary Fig.~\ref{fig:nz}a,b for $Q_1$ and $Q_2$ show the plane spanned by the respective principal axes $x'$ and $y'$, where $n_{z'}$ vanishes (dashed line). Because $g_{z'} \gg g_{x'}, g_{y'}$, the quantization axis swings rapidly toward $\hat{\mathbf z}'$ as soon as the field leaves this plane. Starting from full protection ($|n_{z'}| = 0$) in the plane, $|n_{z'}|$ reaches 0.5 within 0.5--1$^\circ$ of the plane and 0.9 within 2--4$^\circ$, depending on the in-plane direction.

\begin{figure}
  \centering
  \includegraphics[width=\linewidth]{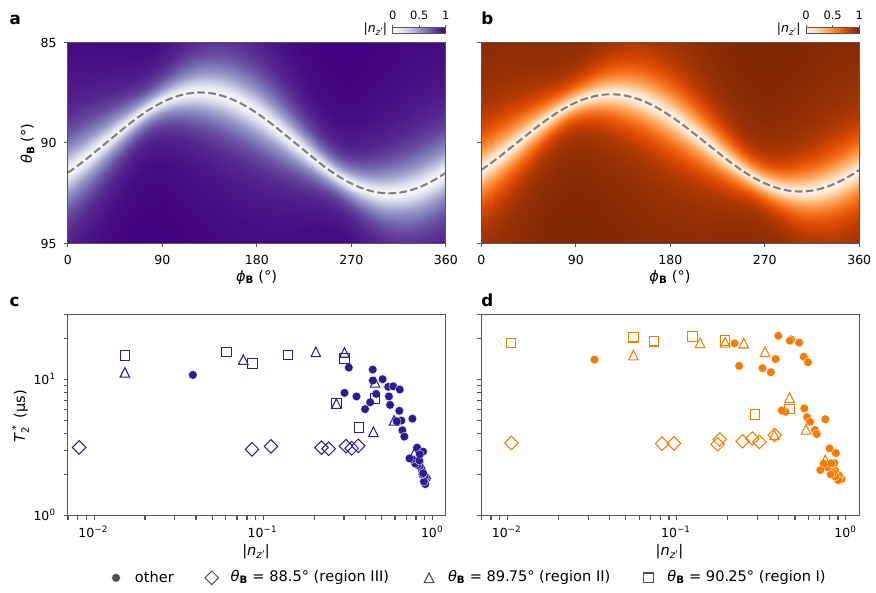}
  \caption{\textbf{Out-of-plane component of the quantization axis and dephasing time.}
  \textbf{a, b,} Magnitude of the projection $|n_{z'}|$ of the quantization axis onto the
  principal axis $\hat{\mathbf z}'$ for $Q_1$ and $Q_2$ respectively, as a function of the
  field azimuth $\phi_{\mathbf{B}}$ and polar angle $\theta_{\mathbf{B}}$.
  \textbf{c, d,} Measured Ramsey dephasing time $T_2^{*}$ against $|n_{z'}|$ for $Q_1$ and
  $Q_2$ respectively. Open markers identify the cuts of Fig.~5 in the main
  text: $\theta_{\mathbf{B}} = 88.5^{\circ}$ (diamonds), $89.75^{\circ}$ (triangles) and
  $90.25^{\circ}$ (squares); filled circles are all other orientations.}
  \label{fig:nz}
\end{figure}

$T_2^{*}$ decreases steadily as $|n_{z'}|$ increases, from about \SI{2}{\micro\second} at
$|n_{z'}| \simeq 1$ to above \SI{10}{\micro\second} for $|n_{z'}| \lesssim 0.3$
(Supplementary Fig.~\ref{fig:nz}c,d). Below this value the trend levels off at
$T_2^{*} \approx \SIrange{15}{20}{\micro\second}$, indicating that hyperfine noise is no
longer the dominant dephasing channel. The clearest deviation is the
$\theta_{\mathbf{B}} = 88.5^{\circ}$ cut (diamonds). Along this cut $|n_{z'}|$ drops by an order of
magnitude as the field approaches the protection plane, yet $T_2^{*}$ stays at about
\SI{3}{\micro\second} for both qubits. This cut crosses a charge-noise hotspot, where the
larger LSES makes charge noise the limiting mechanism (region III).
Suppressing only the hyperfine channel therefore gives no gain there. In contrast, the cuts
at $\theta_{\mathbf{B}} = 90.25^{\circ}$ (squares, region I) and $\theta_{\mathbf{B}} = 89.75^{\circ}$ (triangles, region II) reach $|n_{z'}| \lesssim 0.1$ while staying away
from the charge hotspots, yielding the longest coherence times we measured for both qubits.

\subsection{Charge Noise Dependence}

To identify the charge-noise sweet spot of each qubit in the pair, the measured LSES of the individual gates must be combined into a single figure of merit. Following the model presented in Ref.~\cite{mauro_geometry_2024}, we treat each gate $i \in \{P_1,P_2,B_1,B_2\}$ as an independent source of quasi-static voltage noise with rms amplitude $\Delta V_i^{\mathrm{rms}}$. The resulting
dephasing rate at field orientation $\left(\theta_{\mathbf{B}}, \phi_{\mathbf{B}}\right)$ is
\begin{equation}
  \frac{1}{T_2^*} = \sqrt{2}\,\pi
  \sqrt{\sum_{i} \left(\Delta V_i^{\mathrm{rms}}\right)^2
  \beta_{\|,i}^{2}\!\left(\theta_{\mathbf{B}}, \phi_{\mathbf{B}}\right)} .
  \label{eq:supp_mauro}
\end{equation}

To this model we add an orientation-dependent coherence cap set by the measured
Hahn-echo time $T_2^{\mathrm{H}}\!\left(\theta_{\mathbf{B}}, \phi_{\mathbf{B}}\right)$, scaled by a factor $C$, where $C \ge 1$ enforces the physical ordering $T_2^* \le T_2^{\mathrm{H}}$:
\begin{equation}
  \left(\frac{1}{\sqrt{2}\,\pi\,T_2^*\!\left(\theta_{\mathbf{B}}, \phi_{\mathbf{B}}\right)}\right)^{2}
  = C\left(\frac{1}{\sqrt{2}\,\pi\,T_2^{\mathrm{H}}\!\left(\theta_{\mathbf{B}}, \phi_{\mathbf{B}}\right)}\right)^{2}
  + \sum_{i} \left(\Delta V_i^{\mathrm{rms}}\right)^2
    \beta_{\|,i}^{2}\!\left(\theta_{\mathbf{B}}, \phi_{\mathbf{B}}\right) .
  \label{eq:supp_model}
\end{equation}
A purely charge-noise model predicts that $T_2^*$ diverges wherever all $\beta_{\|,n}$ vanish, whereas the measured $T_2^*$ saturates near the sweet spots. This is due to the presence of other dephasing channels: hyperfine coupling to the $^{73}$Ge nuclear bath, slow drifts of the magnetic field and higher order noise contributions. As the nature of some other noise sources is as well anisotropic, a constant floor therefore cannot describe them and lacking a model that predicts these channels, we use an orientation-dependent cap instead. Without this cap, the extracted $\Delta V_{i}^{\mathrm{rms}}$ would be artificially inflated for each gate, as reported in Ref \cite{piot_single_2022}.

One additional consideration concerns the grouping of the $\Delta V_{i}^{\mathrm{rms}}$ coefficients (Table~\ref{tab:supp_fit}). Eq.~\eqref{eq:supp_model} treats each gate as an independent noise source, so the fit can only separate their contributions if the gates produce different $\beta_{\|,i}$. In our double dot this is not always the case. Over the measured field orientations, the LSES of $P_1$, $P_2$ and $B_2$ are strongly correlated for both qubits, while $B_1$ is largely independent of the other gates. A strong correlation alone,
however, does not prevent the fit from separating two gates, what also matters is whether their LSES are proportional and vanish at the same orientations. We therefore group the gates whose are correlated and present sweetspots at the same orientations. For $Q_1$ this applies to $P_1$, $P_2$ and $B_2$. For $Q_2$ it affects $B_2$, $P_1$. If these gates are not grouped, the fit assigns all of a group's noise to a single gate and sets the others to zero.

This also raises the importance of extending the model to correlated noise as gates acting on the hole in a similar way may also share the same noise sources.

\begin{table}[h]
\centering
\caption{Fit of Eq.~\eqref{eq:supp_model}, for each qubit separately.}
\label{tab:supp_fit}
\begin{tabular}{lcc}
\hline
 & $Q_1$ & $Q_2$ \\
\hline
$C$ & 1.81 & 1.72 \\
$\Delta V_{P_1}^{\mathrm{rms}}$ (mV) & 0.09 & 0.21 \\
$\Delta V_{P_2}^{\mathrm{rms}}$ (mV) & 0.09 & 0.14 \\
$\Delta V_{B_2}^{\mathrm{rms}}$ (mV) & 0.09 & 0.21 \\
$\Delta V_{B_1}^{\mathrm{rms}}$ (mV) & 0.19 & 0.02 \\
Median error on $T_2^*$ & 16\,\% & 10\,\% \\
\hline
\end{tabular}
\end{table}